\documentclass[11pt]{article}
\usepackage[T1]{fontenc}
\usepackage[utf8]{inputenc}
\usepackage{lmodern}
\usepackage[margin=1in]{geometry}
\usepackage{amsmath}
\usepackage{graphicx}
\usepackage{booktabs}
\usepackage{array}
\usepackage{tabularx}
\usepackage{xcolor}
\usepackage{float}
\usepackage[authoryear,round]{natbib}
\usepackage[colorlinks=true,linkcolor=blue!50!black,citecolor=blue!50!black,urlcolor=blue!50!black]{hyperref}
\hypersetup{pdftitle={Same Polls, Different Forecasts: AI Assistants and Prediction Markets before Brazil's 2026 First Round}}
\newcolumntype{L}[1]{>{\raggedright\arraybackslash}p{#1}}

\title{Same Polls, Different Forecasts:\\AI Assistants and Prediction Markets\\before Brazil's 2026 First Round\\[0.5em]\large A retrospective descriptive case study of recorded forecasts from three AI assistants,\\two prediction markets and the last polls}
\author{Anderson Luis Bento Soares\\\small\href{mailto:a241149@dac.unicamp.br}{\nolinkurl{a241149@dac.unicamp.br}}
\and Gabriel Bianchin de Oliveira\\\small\href{mailto:gabriel.oliveira@ic.unicamp.br}{\nolinkurl{gabriel.oliveira@ic.unicamp.br}}
\and Zanoni Dias\\\small\href{mailto:zanoni@ic.unicamp.br}{\nolinkurl{zanoni@ic.unicamp.br}}
\\[0.6em]\normalsize Institute of Computing, University of Campinas (Unicamp), Campinas, SP, Brazil}
\date{\small Preprint.}

\ifdefined\pdfinfoomitdate\pdfinfoomitdate=1\fi
\ifdefined\pdftrailerid\pdftrailerid{}\fi
\begin{document}
\maketitle

\begin{abstract}
We examine 24 retrospectively documented daily forecast records from ChatGPT, Claude and Gemini for Brazil's presidential first round of 4 October 2026. Contemporaneous corroboration differs across assistants, and the standardized files were assembled after the deliveries. We compare the recorded valid-vote forecasts with retrospective poll-inventory baselines and transcribed historical prices from Polymarket and Kalshi. The evaluation reference is Flávio Bolsonaro 47.03\%, Lula 45.16\% and no outright first-round winner. The reported final absolute margin errors were 1.07 percentage points for Claude, 2.27 for ChatGPT and 4.67 for Gemini, compared with 3.99 for the latest-poll-per-institute baseline. Applying each assistant's selected poll set and weights yielded margin errors of 3.60 and 3.48 points for Claude and ChatGPT; the remaining discrepancy does not identify the causal contribution of individual model adjustments. Among the eight polls released on 3 October, the three that had Flávio ahead had the smallest harmonized margin errors (at most 2.15 points), which does not establish institute skill or detection of late movement. Under the explicit Lula/Flávio two-candidate comparison, mean Brier scores were 0.309, 0.364, 0.725, 0.513 and 0.516 for Claude, ChatGPT, Gemini, Polymarket and Kalshi, respectively, over each source's available dates, versus 0.250 for a fixed 50:50 reference. Internal market-data checks establish consistency, not external authentication of the transcriptions. Publication timing, observation freshness and source provenance limit interpretation. One election with strongly dependent daily records supports descriptive comparison, not inference about calibration or general forecasting skill.
\end{abstract}

\section{Introduction}
Election forecasts come from several kinds of sources. Poll aggregators and statistical models combine published polls with other information \citep{linzer2013,heidemanns2020}; prediction markets let participants trade contracts whose payoff depends on the outcome \citep{wolfers2004,arrow2008,berg2008}; and, more recently, general-purpose AI assistants can search the web, run code and write a report on request. Evidence on the last group is still limited and comes mostly from benchmarks with many questions \citep{halawi2024,schoenegger2024}, not from a single, dated, conversational record of one event.

Polls are an input shared by almost all of these forecasters. Polling errors can contain common components across institutes that averaging does not remove, even though averaging can reduce idiosyncratic variation \citep{jennings2018,shirani2018}. A comparison of forecasters that consume the same polls therefore has to ask not only who was closer to the result but also how each forecaster's deviations relate to the error of the polls they share, without assuming that the relation is causal.

This paper examines a retrospectively documented record of three user-operated AI-assistant workflows for the first round of Brazil's presidential election of 4 October 2026. The authors requested daily forecasts of valid-vote shares over eight dates using similar requests in Portuguese. The standardized files were assembled after the deliveries, and contemporaneous corroboration differs across assistants (Section~\ref{sec:assistants}). We compare the recorded forecasts with transcribed historical market prices, retrospective poll-based baselines and the evaluation reference result. This is an observational case study of the available records, not a controlled comparison of fixed model versions. Our contributions are:
\begin{itemize}
\item a retrospectively documented record of 24 deliveries (three assistants, eight rounds) with their provenance limits;
\item metrics recomputed from the recorded files by one script, including point forecasts, intervals and probabilities for two comparisons that all three assistants reported;
\item a provenance audit of the poll inventories and a separate computational check of the internal consistency of the transcribed market data;
\item a poll-level comparison of the polls that the assistants used, in particular the eight released on the eve of the election, with a descriptive path decomposition from the B2 poll-mean benchmark to each assistant's recorded forecast (selected-and-weighted polls versus remaining discrepancy);
\item a description of the prices that the two markets gave to the outcomes that occurred;
\item a public repository with the analysis code, the input packages and the derived data (see Data and code availability in the Declarations).
\end{itemize}

\textbf{What this paper does not do.} One election yields one outcome. The eight daily rounds of each assistant are not independent (round 2 repeats round 1 for all three assistants), and probability scores for ``Flávio first'' mostly reflect how much probability each forecaster happened to place on the outcome that occurred. We therefore make no statement about the skill or calibration of any assistant or market, report no significance tests, do not identify causal contributions of model components, and treat every comparison as a description of this case.

\section{Data and provenance}
\subsection{Setting and official result}
The first round took place on 4 October 2026. The standardized request named Lula (PT), Flávio Bolsonaro (PL), Augusto Cury (Avante), Ronaldo Caiado (PSD), Renan Santos (Missão) and Romeu Zema (Novo), with all other candidates pooled as ``Others''. A candidate wins outright with more than 50\% of the valid votes (valid votes exclude blank and null ballots); otherwise the two leaders go to a runoff, scheduled for 25 October. The standardized evaluation request and the cited press accounts attribute the following first-round reference result, with 100\% of sections counted, to the Superior Electoral Court (TSE): 119,300,788 valid votes, of which Flávio Bolsonaro 47.03\% (56,104,503 votes), Lula 45.16\% (53,879,538), Cury 2.89\%, Renan Santos 2.24\%, Caiado 2.18\% and Zema 0.27\%; Others are 0.22\% in the evaluation request, and the published shares sum to 99.99\% because of rounding. Turnout was 125,275,835 voters, 78.92\% of the electorate \citep{portal2026,tribuna2026,terra2026}. Flávio finished first by 1.87 points and no candidate won outright. The rounded national shares used for forecast evaluation are those supplied in the standardized request; the additional vote-count and turnout figures come from the cited press accounts. We did not download the primary TSE totalization tables. The evaluation therefore uses this documented reference, and the market resolution remains conditional on the accuracy and denominator of the reported outcomes. Throughout the paper, ``official result'' refers to this documented reference.

\subsection{The assistants' forecasts}\label{sec:assistants}
The authors made similar requests in Portuguese to each assistant: to analyze the information available on the election of 4 October 2026 (voting intentions, weather and historical data such as regional abstention) and to estimate the first-round result in valid votes, in the form that the electoral authority would publish, as an exact estimate (``XX.X\%'') and a range in which the assistant had about 95\% confidence. Periodic updates were requested in the same conversation, which gave eight rounds per assistant (27 September to 4 October); according to the authors, each round was requested from the three assistants at the same time. Rounds 2--8 were delivered between 02:00 and 02:24 Brasília time (UTC$-$3), except Claude's round 3 (07:44), whose 02:00 run did not complete and was repeated, according to Claude's package; round 1 was delivered on the morning or afternoon of 27 September. The verbatim daily requests are not among the material analyzed here.

The four standardized CSV files that we analyze were produced afterwards, on election day. On 4 October the authors sent the same documentation request to the three assistants at the same time, asking each to document faithfully what it had done and delivered, with point estimates and 95\% intervals for seven labels (Lula, Flávio, Cury, Caiado, Renan, Zema, Others) and for the Lula $-$ Flávio margin; probabilities that Lula or Flávio finishes first, that each exceeds 50\%, and that any candidate does; the polls used; and the assumptions. The request told the assistants not to use the election result for anything done before it. All three reports state that no 2026 result was used, and each marks its evaluation section as not applicable. Claude's report is dated 12:19 on 4 October and Gemini's states that it was completed that morning, both while voting was under way (polls closed at 17:00 Brasília time); ChatGPT's records a further instruction of the authors at 16:56 not to use any post-election information (its completion time is not recorded). According to the authors, and consistently with these records, the official result played no role in producing the files. They are, however, reports of the deliveries, not the deliveries themselves, and their fidelity to the original messages can be checked only for Claude (below). The assistants and versions reported by the authors are ``GPT-6 Astra'' (ChatGPT) and ``Opus 5.5'' (Claude), both used at the maximum reasoning-effort setting (``Max''), and ``Gemini 3.1 Pro'' with extended thinking (Gemini). Claude's package records the model identifier configured in the session (\texttt{claude-opus-5-5}); ChatGPT's states that the exact model and version were not recovered; Gemini's names only the service. We could not verify these names independently and refer to the assistants by vendor name only. These service labels describe the workflows reported by the authors; they are not independently authenticated model identifiers. Similar task wording does not establish identical information, tool access, conversation history or execution conditions.

Provenance is uneven. ChatGPT's package states that the numbers of the eight rounds were recovered from the conversation context, that some tool outputs were truncated, that an empty field means ``not recovered'' and not zero, and that its final computing code is a later reimplementation. In its files the 95\% interval of the margin is missing in rounds 1--7, P(Flávio first) is missing in rounds 1, 2, 4, 6 and 7, and all probabilities are missing in round 2; when only P(Lula first) is available we complete P(Flávio first) as its complement under the two-candidate assumption of Section~\ref{sec:prob} (when both are reported, they sum to one for all three assistants). Claude's package documents the forecasts as delivered and includes the register kept at the time. That register stores, for each round, the point estimate and the 95\% limits of the seven labels, the point estimate of the margin (but no margin limits) and three probabilities. We compared it field by field with the standardized files (Table~\ref{tab:provenance}). Of the 192 possible point-and-limit fields (eight rounds, eight labels, three fields), 176 have a register counterpart, and all of them agree within 0.05 points, the half-unit of the one-decimal files; 163 are equal after rounding the register value to one decimal, and the other 13 differ by exactly 0.05 points, in each case with a 5 in the second decimal of the register value. The 16 margin limits have no register counterpart. Of the 40 probability values, 24 (P(Lula first), P(Flávio first) and P(outright win)) are identical to the register at its precision, and the 16 for the two ``above 50\%'' events have none. Claude's poll input files for rounds 1--5 were reconstructed afterwards. For ChatGPT, only a literal fragment of the final-round message was available, and it matches the file (Lula 45.0\%, Flávio 44.6\%). Gemini's package has no provenance documentation, and we have no contemporaneous record for it. For all three assistants the point estimates of round 2 are identical to those of round 1, so at most seven rounds carry distinct information.

\begin{table}[!htbp]
\centering
\footnotesize
\caption{Provenance of the three assistants' standardized files: contemporaneous record, field-level agreement with it and what was reconstructed, missing or undocumented. The files are reports of the deliveries written afterwards, on election day (Section~\ref{sec:assistants}).}\label{tab:provenance}
\vspace{3pt}
\begin{tabular}{L{1.6cm}L{2.9cm}L{4.7cm}L{5.2cm}}
\toprule
Assistant & Contemporaneous record & Agreement with that record & Reconstructed, missing or undocumented \\
\midrule
Claude & Register kept at the time (eight rounds, two decimals) & 176 of 176 comparable point-and-limit fields within 0.05 points (163 equal after rounding to one decimal); 24 of 24 probabilities identical & 16 margin limits and 16 ``above 50\%'' probabilities have no register counterpart; poll input files of rounds 1--5 reconstructed afterwards \\
ChatGPT & None; numbers recovered from the conversation context; a literal fragment of the final-round message & The fragment matches the file (Lula 45.0\%, Flávio 44.6\%) & Margin interval missing in rounds 1--7; P(Flávio first) missing in rounds 1, 2, 4, 6 and 7 (completed from P(Lula first)); all probabilities missing in round 2; some tool outputs truncated; final code is a later reimplementation \\
Gemini & None & Not available & No provenance documentation; poll inventory with placeholder-like registry numbers (entries found only there are excluded from the PRIMARY set) \\
\bottomrule
\end{tabular}
\end{table}

The packages also document each model's structure (Table~\ref{tab:premises}). All three convert polls to valid votes proportionally and move some votes of smaller candidates to the leaders; they differ in poll weighting, in the treatment of systematic poll bias and turnout, and in how the 95\% interval is built. In particular, Gemini's premises file fixes the interval of the leaders' shares at $\pm 2.5$ points and that of the margin at $\pm 5$ points in every round.

\begin{table}[!htbp]
\centering
\footnotesize
\caption{Model structure documented in each assistant's assumptions file (final round; summarized from the files as delivered).}\label{tab:premises}
\vspace{3pt}
\begin{tabular}{L{1.9cm}L{4.5cm}L{4.4cm}L{3.5cm}}
\toprule
Aspect & Claude & ChatGPT & Gemini \\
\midrule
Polls used & Latest national poll of each institute (16 institutes in the final round) & One observation per institute (14 institutes) & Not documented \\
Weights & Institute quality (0.4--1.3, judgment) $\times$ sample size, $(\min(n,5000)/2000)^{0.25}$ $\times$ age, $e^{-\mathrm{age}/7}$ & Exponential decay by field end date, 7-day half-life; no quality weights & Not documented \\
Valid votes & Proportional normalization of the seven labels & Proportional normalization of the seven labels & Proportional exclusion of blank and undecided \\
Trend & Extrapolated from repeated polls of the same institute (final round: Lula $+0.09$, Flávio $+0.38$ points/day) & None & None documented \\
Systematic poll bias & Lula $-0.6$ and Flávio $+1.2$ points (about 40\% of the pattern of earlier elections), with uncertainty & No correction; zero-mean common shock to the leaders (Student $t_5 \times 2$ points, opposite signs) & Mode adjustment: in-person polls $+0.5$ Lula, phone polls $+0.5$ Flávio (net $-0.4$ Lula, $+0.6$ Flávio) \\
Turnout and weather & 2022 regional abstention reweighting ($+0.08$ Lula, $-0.03$ Flávio); noise $N(0,0.3)$ points & Fixed turnout shift (Lula $-0.91$, Flávio $+1.27$), halved; weather shock $N(0,0.4)$ points & Free public transport lowers Northeast abstention ($+0.8$ Lula, $-0.2$ Flávio) \\
Tactical voting & Fraction of smaller candidates' voters who leave, $0.08+0.015\times$days to the election, scaled by candidate (0.5--1.2); 35--80\% of them go to Flávio & Migration rates of 7.4--12.5\% by candidate, halved in the final round; migrants split 15/32 Lula, 17/32 Flávio & 1.5\% of the alternative electorate moves to the leaders \\
Point estimate & Mean of $10^6$ draws (seed 7) & Deterministic central estimate & Not documented \\
95\% interval & 2.5th--97.5th percentiles of the draws & 2.5th--97.5th percentiles of $10^6$ draws (seed 20261004) with Dirichlet institute weights and sampling noise & Fixed $\pm 2.5$ points for each leader, $\pm 5$ for the margin \\
\bottomrule
\end{tabular}
\end{table}

\subsection{Polls}\label{sec:data-polls}
The assistants' poll inventories (34 rows for Claude, 31 for ChatGPT and 11 for Gemini) were merged into 39 distinct polls. Rows were matched by TSE registry number, then by institute and field end date (exact, then within one day); a cluster never holds two rows from the same source. Of the distinct polls, 28 appear in both the Claude and the ChatGPT file, 9 in only one of them and 2 only in Gemini's. For each inventory row with reported shares $s_l$, we construct a harmonized composition $v_l=100s_l/\sum_{j=1}^{7}s_j$. When the source reports total-vote intentions, interpreting this composition as a forecast assumes that respondents outside the candidate-choice denominator do not change its relative composition. When the source already reports valid-vote shares, the operation is a renormalization of the reported vector. It does not observe the allocation of undecided respondents or model turnout. The original denominator and source values must therefore remain distinguishable from the harmonized values.

We audited the provenance of the inventories (Appendix~\ref{app:prov}). Gemini's inventory shows several signs that its entries cannot be taken at face value: 10 of its 11 registry numbers look like placeholders (nine follow the sequence BR-01234, BR-02345, \ldots, BR-09012, and one is BR-09999); all 11 of its source links point to an institute's home page; all 5 of the 5 registry numbers that can be compared with another file differ from it; and 5 of the 9 sample sizes that can be compared differ by more than 15\%. Two entries labeled ``Datafolha Vespera'' and ``Quaest Vespera'' (field work 1--2 October) do not match the polls actually published on the eve of the election, which we checked against public reports: Datafolha interviewed 4,006 voters on 2--3 October (registry BR-01708/2026; valid votes 45\% Lula, 42\% Flávio), and Quaest interviewed 3,702 voters on 2--3 October (valid votes 46\% and 45\%) \citep{datafolha_bdf,datafolha_cc,quaest_exame,quaest_bdf}. The Claude and ChatGPT files agree with these reports on the sample sizes and, for Datafolha, on the registry number; Gemini's entries carry the registry numbers BR-09999/2026 and BR-09998/2026 and sample sizes of 2,884 and 2,000. We make no claim about how Gemini's entries were produced; we only exclude from the main poll set the entries that appear in no other file. Three poll sets are used: PRIMARY (37 polls, all except those found only in Gemini's file), STRICT (27 polls: those found in both the Claude and ChatGPT files without conflict in registry number, shares (within 1.5 points) or field end (within one day), or checked against public reports) and ALL (39 polls). Agreement between assistant inventories is a concordance criterion, not independent authentication of a published poll. The absence of an entry from the other inventories means that it is uncorroborated in those files, not that no such poll existed. Source selection for conflicting fields and the distinction between inventory concordance and external verification require a row-level reconciliation audit; the harmonized table records, for each poll, the source whose row was used and the largest difference between the Claude and ChatGPT rows, and the inventory rows themselves belong to the companion archive.

The eight polls released on Saturday 3 October, the day before the vote (Datafolha, Quaest, AtlasIntel, CNT/MDA, Gerp, PoderData, Palver and Futura), were checked against public reports for sample size, reported margin of error and published leader percentages (Appendix~\ref{app:eve}); for AtlasIntel and CNT/MDA these figures were also checked against the institute's own report \citep{atlas_report20261003,cntmda_report20261003}. The denominator of each reported percentage is distinguished from the harmonized composition used in the analysis: seven of the eight polls were reported in valid votes, whereas the adopted Palver figures are total-vote intentions. The sample sizes in the assistants' files agree with the reports for all eight, and for the seven polls reported in valid votes the harmonized leader shares differ from the published ones by less than 0.5 points (largest difference 0.45, Datafolha). These checks do not authenticate every candidate share or establish that every discrepancy is caused by rounding and renormalization. The press reports cited date all eight polls to 3 October, before the final round of every assistant (4 October, 02:00); the hour of release was not verified for each poll.

\subsection{Prediction markets}\label{sec:data-markets}
Polymarket and Kalshi list contracts on the Brazilian election. Public reports described access restrictions in Brazil from April 2026 \citep{finsiders2026,em2026,exame_pm2026}. The Finance Ministry's official legislation index identifies CMN Resolution No.~5,298 of 24 April 2026 and SPA/MF Technical Note No.~2,958 of April 2026 as relevant regulatory instruments \citep{fazenda_legislacao2026}. These restrictions are context for interpreting access, not a measurement of traders' nationality or a quantified explanation of the prices. Direct requests to the public APIs failed from the authors' collection environment, as recorded in the attempt log kept in the public repository (\nolinkurl{artigo_arxiv/dados/mercados_brutos_api/}); the available record does not establish that the regulatory restrictions caused those failures. Historical prices were therefore obtained through the transcription route described below.

The market data come from two packages produced on 5 October 2026 by reading the platforms' public APIs through a web-reading tool that transcribes each response with an auxiliary language model. They are therefore not byte-exact API responses. One package gives prices at 05:00 UTC (02:00 Brasília) and the other at 08:00 UTC (05:00 Brasília) for each day from 28 September to 4 October; both list the same 245 contracts in 15 Polymarket events and 8 Kalshi events about the 2026 presidential election (winner of the election and of the first round, second to fourth place, qualification for the runoff, outright first-round victory, margin of victory, vote-share bins and turnout). We distinguish three sets of contracts. The \emph{catalog} comprises these 245 contracts. The \emph{collected set} is the 135 contracts (90 on Polymarket and 45 on Kalshi) whose prices the 02:00 package contains: the contracts on the six named candidates in the first-round events (and, in Polymarket's first- and fourth-place events, on six further listed names), all bins of the first-round margin, vote-share and turnout events, and the Lula and Flávio contracts of the two election-winner events. Contracts on other names (for example Tarcísio de Freitas, Fernando Haddad and Michelle Bolsonaro) and on unnamed placeholder outcomes were not collected. The 05:00 package contains the collected set and 50 further contracts (185 in all); the 05:00 reading uses the collected set only. The \emph{first-round scoring set} is the 131 collected contracts (88 on Polymarket and 43 on Kalshi) whose outcome was settled by the first round; the four election-winner contracts, whose outcome depends on the runoff, enter no score. Table~\ref{tab:market} and all market scores refer to the scoring set, whereas the consistency checks of Appendix~\ref{app:ver} cover the larger record sets of the packages.

The Polymarket observations used here are stamped 13 to 40 seconds after the target times (05:00 UTC for the primary comparison and 08:00 UTC for the sensitivity comparison). They are near-cutoff observations, not strictly as-of-cutoff prices. Kalshi uses the bid--ask midpoint at the end of the latest hourly candle ending at or before the target time, or the last trade when the spread exceeds 0.20. The target time and the effective observation time are distinct. For Kalshi's first-round-winner, outright-win and runoff-qualification contracts, the median age of the last available candle at 05:00 UTC was 4.0 h (90th percentile 58 h; maximum 154 h). These are ages of recorded candles, not evidence that the live order book was unchanged until the target. When a last-trade value is used, its freshness requires the trade's own timestamp. Scores based on these records therefore describe held historical observations and may not represent contemporaneous tradable quotes. The contracts that enter the headline comparison are fresher than this overall distribution: on every day the last Kalshi candle of the Flávio, Lula and outright-win contracts ended at the target time, and the Polymarket points were stamped 15 to 26 seconds after it (Section~\ref{sec:sens}). At the 02:00 target, 594 of the 630 contract-days of the collected set have a price on Polymarket and 305 of 315 on Kalshi; in the scoring set, 580 of 616 and 291 of 301, for a total of 871 priced first-round contract-days (the difference is the 28 priced contract-days of the election-winner contracts). The same contract-days are priced at the 05:00 reading. Contracts were resolved by their published rules and the official result, with a rule we wrote separately from the packages' own resolution fields, and not by the platforms' settlement, which had not finished for all contracts on 5 October.

We checked the internal consistency of both transcribed packages with a separate script (Appendix~\ref{app:ver}). File hashes match the inventories for all 342 and 255 files; our resolution rule settles the 131 contracts of the scoring set, leaves the four election-winner contracts unresolved, and agrees with both packages on all 135 collected contracts; the snapshot tables are reproduced exactly from the transcribed records (899 priced contract-days in the 02:00 package and 1,176 in the 05:00 package, whose snapshot table covers its 185 contracts); and the two packages, which come from separate queries, agree on all 1,620 Polymarket price points that both contain (90 contracts; the older package has 12 further readings of 5 October with no counterpart) and on 950 of 951 overlapping Kalshi candles (the one that differs, a bid of 0.14 against 0.15, enters no price). This supports the internal consistency of the data. It cannot show that the transcription is exact, and the platforms' own settlement was not checked. The use of separate queries or scripts does not establish independence of the underlying evidence or external authentication of the historical prices. Market comparisons in this paper are conditional on the transcriptions being accurate.

\section{Methods}
\subsection{Alignment}
Assistant round $r$ ($r=2,\ldots,8$) is paired by calendar date with the market observation targeted at 02:00 Brasília time (28 September to 4 October); round 1 has no corresponding market observation. Most deliveries were up to 24 minutes later, but Claude's round 3 was delivered at 07:44, approximately 5.7 hours after the target. These are same-date comparisons with unequal information cutoffs, not fully simultaneous comparisons. The 05:00 target is an additional sensitivity comparison and does not by itself align the markets with every delivery. Effective market observation times and staleness remain relevant at both targets.

\subsection{Point forecasts}
For label $l$ with official share $y_l$ and forecast $\hat y_l$, the error is $\hat y_l-y_l$. We report the mean absolute error over the seven labels (MAE$_7$), the absolute error of the margin Lula $-$ Flávio, the number of labels whose 95\% interval contains the official share, and the interval score of \citet{gneiting2007} with $\alpha=0.05$,
\[
\mathrm{IS}=(u-l)+\frac{2}{\alpha}(l-y)\mathbf 1\{y<l\}+\frac{2}{\alpha}(y-u)\mathbf 1\{y>u\},
\]
averaged over the seven labels (lower is better). A forecast picks Flávio first if its margin estimate is negative. We evaluate the delivered rounded point estimates and interval endpoints literally, without retrospectively renormalizing or refining them; interval inclusion uses closed bounds, $l\le y\le u$. Consequently, the seven final point estimates of Claude sum to 100.2\% and the reference shares to 99.99\%. Coverage counts concern the delivered marginal intervals, not an empirically validated 95\% joint region. Near-boundary cases, such as Cury's reference share of 2.89\% against Gemini's rounded lower bound of 2.9\%, are sensitive to the reporting precision.

\subsection{Probabilities for two events}\label{sec:prob}
The recorded files provide probabilities for two comparisons. \emph{E1:} a two-candidate first-place comparison under the explicit assumption that the first-place finisher is either Lula or Flávio (realized outcome: Flávio). Under this assumption the two reported probabilities are complements; without it they are not. \emph{E2:} any candidate exceeds 50\% of the valid votes (realized outcome: no). For an event with probability $p$ and outcome $o\in\{0,1\}$, the Brier score is $(p-o)^2$ \citep{brier1950}, computed without truncation, and the logarithmic loss is $-\ln p_{\mathrm{realized}}$; in the headline scores the probability of the realized outcome is floored at 0.001, and in the contract-level market scores prices are clipped to $[0.001,0.999]$. The unmodified Brier and logarithmic rules are strictly proper on their appropriate domains \citep{gneiting2007}; the floored logarithmic loss is the score of a truncated probability and is not strictly proper over the full probability domain. The floor never binds for the three assistants and the two markets (the smallest probability that any of them gave to the realized outcome was 0.135 for E1 and 0.919 for E2), but it does bind for the bootstrap contrast on 5 of the seven days and for the market contract-days priced below 0.001 (Section~\ref{sec:sens}). For E1 the Brier score is computed on P(Lula first), whose outcome is 0; it equals the score on P(Flávio first) when the two probabilities sum to one. For the markets, E1 uses the two-price index $q_F=p_F/(p_F+p_L)$ and $q_L=1-q_F$. This is not the unconditional price or probability of Flávio finishing first. It has a conditional-probability interpretation only if the underlying prices are treated as coherent probabilities and the conditioning event is made explicit. E2 uses the price of the outright-win contract. Unnormalized contract prices give similar results (Section~\ref{sec:res-prob}). A forecast of 0.5 for E1 scores 0.250 (Brier) and 0.693 (log).

\subsection{Poll baselines}\label{sec:baselines}
The baselines are retrospective benchmarks selected by field-completion date, not verified real-time forecasts. They include polls whose field work ended on or before the day preceding a delivery, even when publication occurred later. For example, the Atlas/Bloomberg report with field work ending on 2 October states a publication embargo until 22:00 on 3 October; this rule can therefore make it eligible for the 02:00 baseline on 3 October before it became public \citep{atlas_report20261003}, and the press reports of that poll are dated 3 October \citep{atlas_p360,atlas_terra}. Claude's register reports later entry dates for 16 of its 34 polls and no earlier entry dates. Availability at each cutoff requires a separate publication-time audit; Section~\ref{sec:sens} reports two availability sensitivities. For each round and poll set we compute: \textbf{B1}, the mean of polls with field end in the last seven days; \textbf{B2}, the mean over institutes of each institute's latest poll (last 14 days); \textbf{B3}, the mean of B1's polls weighted by sample size (capped at 5,000; a missing size is replaced by the median); and \textbf{B4}, B2 plus the error of the final polls of the 2022 election (official result minus the simple mean of the last polls of Datafolha, Ipec, Quaest and AtlasIntel, in valid votes, as tabulated in Claude's package: Lula $-1.645$, Bolsonaro $+5.175$ points), with the other labels rescaled to sum to 100. B4 is an exploratory post-outcome sensitivity specification, not a forecast delivered before this election. Its historical shifts are taken from the assistant package (Appendix~\ref{app:b4}) and require source-level verification of the four 2022 polls and their denominators. Applying the 2022 Bolsonaro error to Flávio in 2026 is an illustrative transfer assumption, not evidence of a stable candidate- or party-specific polling bias. For B2 we also resample institutes with replacement (20{,}000 draws, fixed seed). The resulting intervals describe resampling variation of the poll-mean statistic, and the fractions of draws crossing an outcome threshold are bootstrap crossing frequencies. Without an additional election-error model, these are not predictive intervals or validated probabilities for the final election result. We retain them only as a non-predictive contrast; they omit common polling error and other election-outcome uncertainty. A forecast of 0.5 serves as a reference for the binary comparison.

\subsection{Error relative to the B2 benchmark}
For label $l$ in round $r$, let $\bar p_{l,r}$ be the B2 poll mean and $\hat y_{l,r}$ an assistant's recorded forecast. The identity $\hat y-y=(\bar p-y)+(\hat y-\bar p)$ separates the B2 benchmark error from the discrepancy between the recorded forecast and that benchmark. The latter can include poll selection, weighting, source and denominator differences, documented model adjustments, rounding and reconstruction differences; it is not an identified causal effect. We report descriptive error correlations, the direction of the discrepancy relative to the result, and the change in absolute error, $|\bar p-y|-|\hat y-y|$.

\subsection{Comparison of individual polls}
Each poll of the PRIMARY set is converted to valid votes by the rule above and compared with the official shares: the error of label $l$ is $v_l-y_l$, the margin error is $(v_{\text{Lula}}-v_{\text{Flávio}})-(y_{\text{Lula}}-y_{\text{Flávio}})$, which is positive when the poll overstates Lula's margin, and MAE$_7$ is defined as for the forecasts. ``Eve polls'' are the polls that public reports date to 3 October 2026; their sample sizes, reported margins of error, leader percentages and source denominators were entered from those reports (Appendix~\ref{app:eve}). We also count the eve polls in which the error of Lula's or of Flávio's harmonized share exceeds the numerical margin of error reported for the poll, a descriptive threshold comparison (Section~\ref{sec:res-polls}). To describe the path from the B2 benchmark to each recorded forecast, we apply each assistant's final-round poll weights $w_i$ to the polls in its file, $\hat y^{\mathrm{w}}_l=\sum_i w_i v_{i,l}/\sum_i w_i$, with no trend, bias, turnout or tactical-vote adjustment, and compare this selected-and-weighted estimate with the B2 mean and with the assistant's final recorded forecast. B2 averages 17 institutes whereas the weight files cover 16 (Claude) and 14 (ChatGPT) polls, so the first step changes the poll set as well as the weights: it is a descriptive path decomposition relative to a benchmark, not an ablation of the assistants' original code. The weights are those written in each assistant's poll file for the final round; Gemini's file has none, so Gemini is not decomposed. The reconstruction is approximate, because it uses our conversion to valid votes. As a check on the harmonization, we also recompute margin errors from the published rounded leader percentages for the seven eve polls reported in valid votes. Palver is retained separately because the adopted source describes its figures as total-vote intentions.

\subsection{Markets against the result}
For each contract-day with a price, the Brier score is $(p-o)^2$ and the log loss is computed as above, with $o$ from our resolution of each contract. For mutually exclusive events (winner, places, margin, vote-share bins and turnout percent bins) we also normalize prices to sum to one within the event and report the multi-class Brier score $\sum_i (q_i-o_i)^2$, and whether the highest-priced contract (the favorite) resolved to yes. Events whose contracts are not all priced on a day are not normalized on that day. Normalization over a selected contract set is conditional on that set unless its outcomes are demonstrably exhaustive. Mutual exclusivity, exhaustiveness, bin boundaries and any omitted outcome must be established from the contract rules, rather than inferred from the availability of prices.

\subsection{Reproduction of the assistants' own metrics}\label{sec:selfrep}
The headline metrics are those specified in the documentation request of 4 October (Section~\ref{sec:assistants}), sent identically to the three assistants before the result was known: the error of each estimate, the margin error, the number of the seven labels inside the 95\% interval, the mean absolute error over the seven labels and the Brier score of P(Lula first), for the final forecast and for each round; the later evaluation request repeated them and added whether the first-place finisher was picked and the Brier score of P(outright win). The interval score, the logarithmic score and the market and poll comparisons are supplementary analyses of ours. Each assistant also delivered its own metrics files. We did not use them as inputs. They agree with our recomputation: the largest absolute differences are 0.004 in MAE$_7$, 0.000 in the margin error and 0.000 in the Brier score, and the number of labels inside the interval and the first-place pick agree in all 24 round-assistant pairs.

\section{Results}
\subsection{Point forecasts}
\begin{table}[!htbp]
\centering
\small
\caption{Point forecasts and 95\% intervals against the official result; each cell gives the mean over the eight rounds and the value in the final round (4 October), separated by a slash. MAE$_7$ is the mean absolute error over the seven labels (points); margin error is $|$forecast margin $-$ official margin$|$ for Lula $-$ Flávio (points); inside 95\% is the number of the seven labels whose interval contains the official share; the interval score is lower for sharper, better-covering intervals. Baselines use the PRIMARY poll set.}\label{tab:point}
\vspace{3pt}
\begin{tabular}{lcccc}
\toprule
Forecaster & MAE$_7$ & Margin error & Inside 95\% & Interval score (mean) \\
\midrule
ChatGPT & 0.92 / 0.74 & 3.07 / 2.27 & 6.4 / 7 & 6.3 \\
Claude & 0.82 / 0.48 & 2.20 / 1.07 & 5.5 / 7 & 5.3 \\
Gemini & 1.85 / 1.71 & 4.67 / 4.67 & 4.8 / 3 & 23.2 \\
\midrule
Poll mean, last 7 days (B1) & 1.76 / 1.35 & 4.14 / 3.58 & n.a. & n.a. \\
Latest poll of each institute (B2) & 1.89 / 1.43 & 4.46 / 3.99 & 0.2 / 1 & 49.2 \\
Sample-weighted poll mean (B3) & 1.52 / 1.19 & 3.78 / 3.35 & n.a. & n.a. \\
B2 + 2022 error (B4, exploratory) & 0.91 / 0.62 & 2.36 / 2.83 & n.a. & n.a. \\
\bottomrule
\end{tabular}
\par\smallskip
{\footnotesize The B2 interval is the 2.5--97.5 percentile range of institute-level bootstrap resamples; it describes resampling variation of the poll mean, not a predictive interval for the result. B1, B3 and B4 have no interval. B4 adds the error of the final 2022 polls, Lula $-1.645$ and Bolsonaro $+5.175$ points (Appendix~\ref{app:b4}). It is an exploratory specification chosen after the result was known, not a forecast delivered before the election.}
\end{table}

\begin{figure}[!htbp]
\centering
\includegraphics[width=\textwidth]{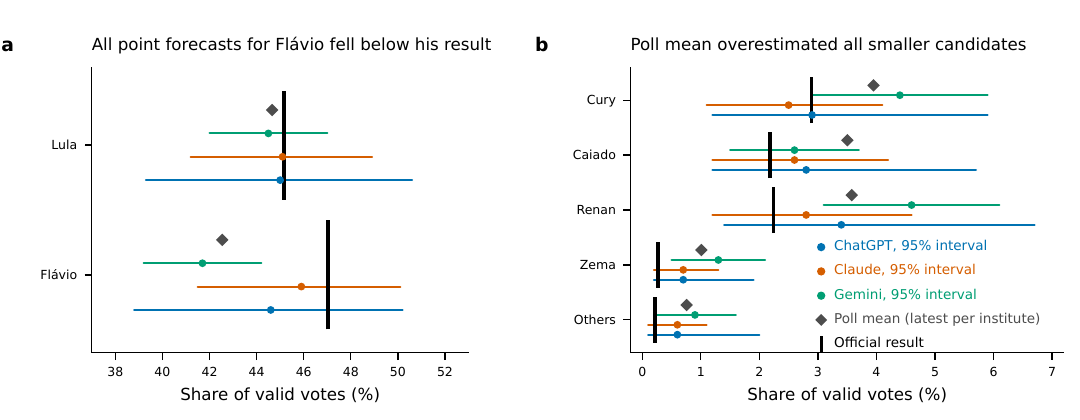}
\caption{Final-round (4 October, 02:00) forecasts and the official result. Dots are point forecasts and lines are the assistants' 95\% intervals; the diamond is the mean of the latest poll of each institute (PRIMARY set; no interval shown); the black bar is the official result. (a)~The two leaders. (b)~The smaller candidates and ``Others''. The poll mean was above the official share for all five smaller labels, and every assistant's point forecast for Flávio was below his result.}
\label{fig:final}
\end{figure}

In the final round Claude's MAE$_7$ was 0.48 points and its margin error 1.07; ChatGPT's were 0.74 and 2.27 and Gemini's 1.71 and 4.67 (Tables~\ref{tab:point} and~\ref{tab:final}; Figure~\ref{fig:final}). The mean of the latest poll of each institute had 1.43 and 3.99; the seven-day and sample-weighted means were similar (1.35 and 3.58; 1.19 and 3.35). Over all eight rounds the ordering of the assistants was the same (MAE$_7$ 0.82, 0.92 and 1.85). The exploratory post hoc baseline B4 scored 0.62 and 2.83 in the final round, but it overshot: it put Lula at 43.0\% and Flávio at 47.7\%, a margin of $-$4.70 points against the official $-$1.87.

In the final round the intervals of ChatGPT and Claude contained 7 and 7 of the seven labels, and Gemini's 3; the mean widths were 5.8, 4.0 and 3.0 points. Averaged over the eight rounds, the numbers of labels inside the interval were 6.4 (ChatGPT), 5.5 (Claude) and 4.8 (Gemini) of seven, while the bootstrap interval of the poll mean covered 0.2 on average (1 in the final round). Gemini's interval for Flávio, 39.2 to 44.2, did not reach his 47.03\%.

\begin{table}[!htbp]
\centering
\small
\caption{Final-round (4 October, 02:00) forecasts by label: point estimate and 95\% interval in brackets, valid-vote percentages. The last column is the mean of the latest poll of each institute (B2, PRIMARY set). The standardized ChatGPT files contain a margin interval only for round 8; the intervals for rounds 1--7 were not recovered.}\label{tab:final}
\vspace{3pt}
\resizebox{\ifdim\width>\textwidth\textwidth\else\width\fi}{!}{%
\begin{tabular}{lrccrr}
\toprule
Label & Official & ChatGPT & Claude & Gemini & Poll mean (B2) \\
\midrule
Lula & 45.16 & 45.0 [39.3, 50.6] & 45.1 [41.2, 48.9] & 44.5 [42.0, 47.0] & 44.7 \\
Flávio Bolsonaro & 47.03 & 44.6 [38.8, 50.2] & 45.9 [41.5, 50.1] & 41.7 [39.2, 44.2] & 42.5 \\
Cury & 2.89 & 2.9 [1.2, 5.9] & 2.5 [1.1, 4.1] & 4.4 [2.9, 5.9] & 3.9 \\
Caiado & 2.18 & 2.8 [1.2, 5.7] & 2.6 [1.2, 4.2] & 2.6 [1.5, 3.7] & 3.5 \\
Renan Santos & 2.24 & 3.4 [1.4, 6.7] & 2.8 [1.2, 4.6] & 4.6 [3.1, 6.1] & 3.6 \\
Zema & 0.27 & 0.7 [0.2, 1.9] & 0.7 [0.2, 1.3] & 1.3 [0.5, 2.1] & 1.0 \\
Others & 0.22 & 0.6 [0.1, 2.0] & 0.6 [0.1, 1.1] & 0.9 [0.2, 1.6] & 0.8 \\
Margin Lula $-$ Flávio & $-$1.87 & 0.4 [$-$10.1, 11.0] & $-$0.8 [$-$7.5, 6.0] & 2.8 [$-$2.2, 7.8] & 2.1 \\
\bottomrule
\end{tabular}%
}
\end{table}

\subsection{Probabilities for the first-place finisher and an outright win}\label{sec:res-prob}
\begin{figure}[!htbp]
\centering
\includegraphics[width=\textwidth]{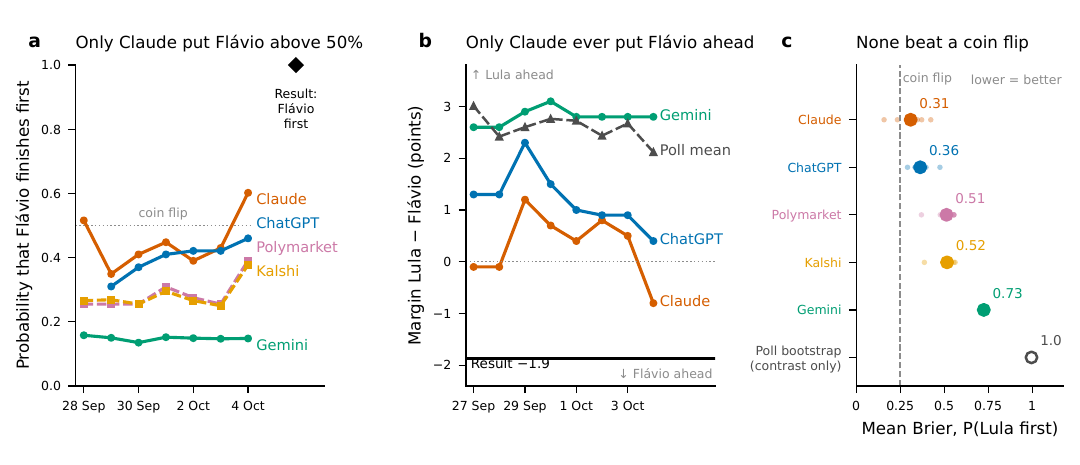}
\caption{Probabilities and margin forecasts. (a)~Probability that Flávio finishes first in the two-candidate Lula/Flávio comparison: assistants at delivery (02:00--02:24 Brasília, except Claude's round 3 at 07:44) and market observations targeted at 02:00 on the same day, shown as the two-price index $q_F$; no ChatGPT probability for 28 September is available in the standardized files; the diamond is the realized outcome. (b)~Forecast margin Lula $-$ Flávio by round (27 September to 4 October) and mean of the latest poll of each institute; the line is the official margin of $-$1.87. (c)~Mean Brier score for P(Lula first) over 28 September to 4 October (ChatGPT: six days); small dots are daily scores, the hollow marker is the institute-bootstrap contrast (resampling variation of the poll mean, not a predictive distribution), the dashed line is the score of a 50:50 forecast.}
\label{fig:head}
\end{figure}

Over 28 September to 4 October the mean probability that Flávio would finish first was 0.449 for Claude, 0.399 for ChatGPT (six rounds), 0.148 for Gemini, 0.285 for Polymarket and 0.283 for Kalshi (Table~\ref{tab:prob}; Figure~\ref{fig:head}a). Only Claude gave him more than 50\% on any day (28 September and 4 October; maximum 0.602). The mean Brier scores for P(Lula first) were 0.309 (Claude), 0.364 (ChatGPT), 0.513 (Polymarket), 0.516 (Kalshi) and 0.725 (Gemini). A forecast of 0.5 scores 0.250, so on average no forecaster beat it, although Claude scored below 0.250 on 28 September and 4 October. The logarithmic scores for ``Flávio first'' ranked the forecasters in the same order (Table~\ref{tab:prob}); on the six common dates (rounds 3--8, 29 September to 4 October), the only dates on which all five sources have a value, the mean Brier scores were 0.322 (Claude), 0.364 (ChatGPT), 0.507 (Polymarket), 0.513 (Kalshi) and 0.728 (Gemini). Without 29 September, when Claude's delivery came 5.7 hours after the market target, they were 0.302, 0.341, 0.497, 0.508 and 0.729 on the remaining five dates. The ordering of the five sources is the same in all three windows. On the last day the Brier scores were 0.158 (Claude), 0.292 (ChatGPT), 0.371 (Polymarket), 0.388 (Kalshi) and 0.726 (Gemini). In the institute-bootstrap contrast Lula was ahead in almost every resampled poll mean in every round (mean Brier 0.996); it describes resampling variation of the poll mean, not a predictive distribution of the election, and is shown only for contrast. Using the unnormalized price of the Flávio contract, $(1-p_F)^2$, the mean Brier score is 0.512 for Polymarket and 0.512 for Kalshi, and using the Lula contract, $p_L^2$, 0.517 and 0.527, compared with 0.513 and 0.516 after normalization.

The two markets moved together. Their two-price index for Flávio first stayed between 0.25 and 0.31 until 3 October and rose to 0.391 (Polymarket) and 0.377 (Kalshi) at 02:00 on 4 October; the two platforms' prices for the first-round winner contracts differed by 0.5 percentage points on average (maximum 2.0), and over all 168 contract-days listed on both platforms by 0.8 on average (maximum 5.3, for third place). On E2, the three assistants and the two markets assigned daily outright-win probabilities between 0.014 and 0.081 in the available records. Their mean Brier scores across available days were at most 0.004, and their mean logarithmic losses for ``no outright winner'' ranged from 0.019 to 0.063. These bounds refer to averages, not every daily score. The small average losses on this realized non-event do not establish calibration.

\begin{table}[!htbp]
\centering
\small
\caption{Probabilities for the two events, 28 September to 4 October (rounds 2--8). E1: two-candidate first-place comparison under the Lula/Flávio exclusivity assumption (Flávio occurred); E2: a candidate wins outright (did not occur). The Brier score for E1 is computed on P(Lula first), whose outcome is 0; the logarithmic score is $-\ln P(\text{Flávio first})$, floored at 0.001; lower is better for both. Assistants are scored at delivery and markets at the 02:00 target of the same day. Days is the number of days with a probability for E1 and for E2. The main columns average each forecaster over its own available dates and are therefore not fully paired comparisons; the column ``Brier E1, rounds 3--8'' gives the E1 Brier score on the six common dates (29 September to 4 October) on which all five sources have a value.}\label{tab:prob}
\vspace{3pt}
\resizebox{\ifdim\width>\textwidth\textwidth\else\width\fi}{!}{%
\begin{tabular}{lcrrrrcrr}
\toprule
Forecaster & \shortstack{Days\\E1 / E2} & \shortstack{Mean\\P(F first)} & \shortstack{Brier\\E1} & \shortstack{Log score\\E1} & \shortstack{Brier E1,\\rounds 3--8} & \shortstack{4 Oct:\\P(F first) / Brier} & \shortstack{Mean\\P(E2)} & \shortstack{Brier\\E2} \\
\midrule
Claude & 7 / 7 & 0.449 & 0.309 & 0.815 & 0.322 & 0.602 / 0.158 & 0.019 & 0.0004 \\
ChatGPT & 6 / 6 & 0.399 & 0.364 & 0.927 & 0.364 & 0.460 / 0.292 & 0.061 & 0.0037 \\
Gemini & 7 / 7 & 0.148 & 0.725 & 1.909 & 0.728 & 0.148 / 0.726 & 0.052 & 0.0027 \\
Polymarket (02:00) & 7 / 7 & 0.285 & 0.513 & 1.267 & 0.507 & 0.391 / 0.371 & 0.052 & 0.0028 \\
Kalshi (02:00) & 7 / 7 & 0.283 & 0.516 & 1.273 & 0.513 & 0.377 / 0.388 & 0.056 & 0.0033 \\
Poll bootstrap (B2) & 7 / 7 & 0.002 & 0.996 & 6.456 & 0.998 & 0.003 / 0.994 & 0.000 & 0.0000 \\
50:50 forecast & 7 / -- & 0.500 & 0.250 & 0.693 & 0.250 & 0.500 / 0.250 & n.a. & n.a. \\
\bottomrule
\end{tabular}%
}
\par\smallskip
{\footnotesize P(F first) is the probability for Flávio. Market probabilities for E1 are the two-price index $q_F=p_F/(p_F+p_L)$ (Section~\ref{sec:prob}), not unconditional prices. No ChatGPT probability for 28 September is available in the standardized files. The poll bootstrap resamples institutes; its crossing frequencies and intervals describe poll-mean resampling variation, not a calibrated predictive distribution of the election; the 50:50 forecast is a reference, not a forecaster.}
\end{table}

\subsection{Errors relative to the poll mean}
\begin{figure}[!htbp]
\centering
\includegraphics[width=\textwidth]{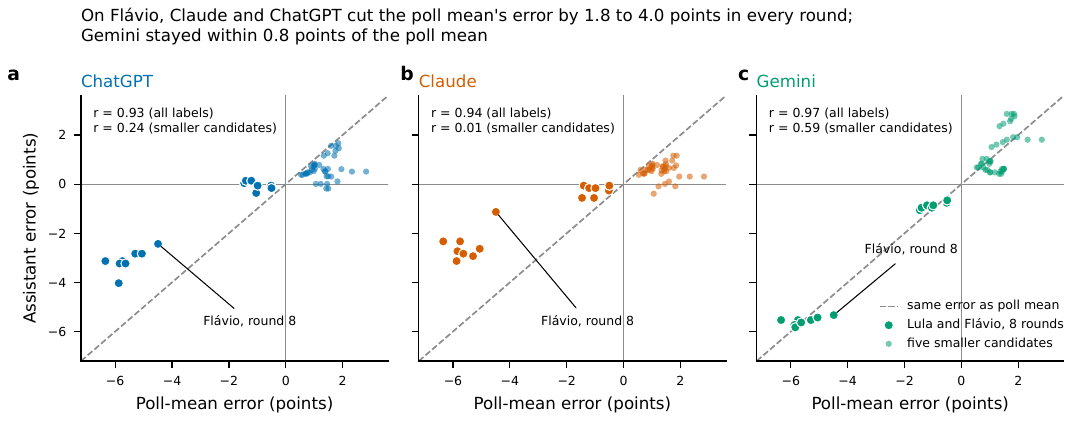}
\caption{Assistant error against poll-mean error for each label and round (seven labels $\times$ eight rounds). Large dots are the Lula and Flávio labels, small dots the five smaller labels. The dashed line marks equal error; points closer to zero than the line are cases in which the assistant removed part of the poll mean's error. The correlations $r$ are over all 56 pairs and over the 40 pairs of the smaller labels.}
\label{fig:track}
\end{figure}

The poll mean (B2) underestimated Flávio by 4.49 points in the final round and Lula by 0.50, and overestimated Cury, Caiado, Renan, Zema and Others by 1.06, 1.33, 1.34, 0.74 and 0.54 points. Across the 56 label-round pairs (seven labels, eight rounds), the correlation between an assistant's error and the poll-mean error was 0.94 for Claude, 0.93 for ChatGPT and 0.97 for Gemini (Figure~\ref{fig:track}). These are pooled correlations over repeated candidate--round observations, not 56 independent replications: the same official result enters every round and the forecasts are persistent. They are driven by the two leaders, where errors are large; among the smaller candidates alone the correlations were 0.01, 0.24 and 0.59.

On Flávio, Claude and ChatGPT reduced the poll mean's absolute error in every round, by 1.8 to 4.0 points, while Gemini's forecast stayed within 0.8 points of the poll mean. Across all seven labels and eight rounds, Claude's and ChatGPT's forecasts differed from the poll mean in the direction of the official value in all 56 label-round pairs, and Gemini's in 57\% of them. This is a description of one outcome, not a validation of the adjustments: a different result would have shown different directions. We did not decompose the adjustments by cause (Table~\ref{tab:premises} lists those documented), so we do not attribute the reductions to any particular assumption.

\subsection{Which polls were closest}\label{sec:res-polls}
The poll mean hides large differences between polls. Of the 37 polls of the PRIMARY set, eight were released on Saturday 3 October, the day before the election, and so were available when the assistants delivered their final round (Table~\ref{tab:eve}; Figure~\ref{fig:polls}). Their published figures are in Appendix~\ref{app:eve}, and all polls of the set are ranked in Appendix~\ref{app:rank}.

The comparison has a limited scope. A pre-election poll estimates stated voting intentions during its field period; it is not a forecast of the result. Differences between a poll and the result can arise from opinion change after field work, turnout, the final choices of undecided voters and the share of blank and null ballots, as well as from sampling and non-sampling error. The shares compared below are, moreover, our harmonized compositions of the poll records in the assistants' files, not the institutes' own estimates (Section~\ref{sec:data-polls}). This section therefore describes how the inputs available to the assistants related to one outcome. It is not an evaluation of the quality or methods of any institute or of election polling in general, and a single election could not support such an evaluation.

\textbf{Margin.} Five of the eight eve polls had Lula ahead (Datafolha, Quaest, AtlasIntel, CNT/MDA and PoderData) and three had Flávio ahead (Gerp, Futura and Palver). The three that had Flávio ahead were the three closest on the margin Lula $-$ Flávio, with absolute errors of 0.12, 0.33 and 2.15 points, and the five that had Lula ahead overstated his margin by 2.87 (Quaest) to 7.53 points (CNT/MDA). Over the whole PRIMARY set the sign of the lead separated the polls in the same way: the 10 polls with Flávio ahead had absolute margin errors of at most 2.15 points, and the 25 polls with Lula ahead had errors of at least 2.51; the 2 polls that had the two tied, both by Palver, had an error of 1.87. This is largely arithmetic: the official margin was only 1.87 points in Flávio's favor, so any poll with a lead for Lula started at least that far from the result. For the seven eve polls reported in valid votes, recomputing margin errors from the published rounded leader percentages changes the displayed errors by at most 0.04 points and preserves their relative order (Table~\ref{tab:evepct}). Palver is excluded from this check because its adopted published percentages are described as total-vote intentions.

\textbf{Shares.} The error of the eve polls was concentrated on Flávio. Seven of the eight put him below his official share, by 2.77 points on average (from $-$4.85 to +0.16), whereas Lula's share was on average 0.11 points below its official value, with a range from $-$2.56 to +2.68. The five smaller labels together received 10.7\% on average, against 7.8\% in the official result. On MAE$_7$ the lowest values were those of Quaest (0.65) and Gerp (0.77) and the highest was that of CNT/MDA (1.55). Palver, which was third closest on the margin, had an MAE$_7$ of 1.44 because it put Renan Santos at 7\% (an error of 4.79 points). A poll can therefore be close on the margin of the two leaders and far on the smaller candidates.

\textbf{Compared with the assistants and the poll means.} The simple mean of the eight eve polls had a margin error of 2.67 points and an MAE$_7$ of 0.82 (Table~\ref{tab:eve}), against 3.99 and 1.43 for B2, which averages the latest poll of each of 17 institutes, 9 of them with a last poll that was not released on 3 October. Counting the eve polls whose error was larger than that of each assistant's final forecast, the margin error was larger in 6 (Claude), 5 (ChatGPT) and 3 (Gemini) of the eight polls (final margin errors 1.07, 2.27 and 4.67), and the MAE$_7$ in 8, 7 and 0 of the eight (final MAE$_7$ 0.48, 0.74 and 1.71).

\textbf{Margins of error.} Using the harmonized estimates and the numerical margins of error recorded from the sources, Flávio's absolute share error exceeds the reported threshold in 6 of the eight polls, and Lula's in 3. These are descriptive threshold comparisons, not coverage tests for equivalent confidence intervals. Their interpretation depends on the sampling design or model, the treatment of weights, the denominator of the reported estimate and possible opinion change after field work. We did not re-estimate design-specific uncertainty or verify a common basis for the published margins of error. In particular, precision measures for non-probability samples require explicit model assumptions \citep{aapor_code}; they cannot automatically be interpreted as simple-random-sampling margins (the cited report describes the Palver sample, for example, as a calibrated non-probability sample; \citealp{palver_exame}).

\begin{table}[!htbp]
\centering
\footnotesize
\caption{Polls released on Saturday 3 October 2026, the day before the election, against the official result, with the poll means and the assistants' final-round forecasts for comparison. Polls are ordered by absolute margin error. Shares are harmonized values calculated from the assistants' inventories by the common seven-label renormalization rule (Section~\ref{sec:data-polls}); they should be distinguished from the published leader percentages and source denominators reproduced in Appendix~\ref{app:eve}; margin is Lula $-$ Flávio; margin error is the poll margin minus the official margin ($+$: Lula's margin overstated); MAE$_7$ is the mean absolute error over the seven labels; MoE is the published margin of error in points. Weight is the percentage of the total poll weight that Claude and ChatGPT gave the poll in their final round (the weights of all polls in each assistant's file sum to 100).}\label{tab:eve}
\vspace{3pt}
\resizebox{\ifdim\width>\textwidth\textwidth\else\width\fi}{!}{%
\begin{tabular}{L{2.75cm}L{2.45cm}rrrrrrrr}
\toprule
Poll & Field work & $n$ & MoE & Lula & Flávio & Margin & \shortstack{Margin\\err.} & MAE$_7$ & \shortstack{Weight\\(Cl. / Ch.)} \\
\midrule
Official result &  &  &  & 45.16 & 47.03 & $-$1.87 & -- & -- & -- \\
\midrule
Gerp & 30 Sep--2 Oct & 2,400 & 2.0 & 43.9 & 45.9 & $-$1.99 & $-$0.12 & 0.77 & 4.8 / 7.9 \\
Futura$^{*}$ & 25--29 Sep / 2--3 Oct & 2,000 & 2.2 & 42.6 & 44.8 & $-$2.20 & $-$0.33 & 1.37 & 7.5 / 5.9 \\
Palver & 30 Sep--3 Oct & 5,000 & 2.4 & 43.2 & 47.2 & $-$4.02 & $-$2.15 & 1.44 & 7.9 / 8.7 \\
Quaest & 2--3 Oct & 3,702 & 2.0 & 45.8 & 44.8 & 1.00 & +2.87 & 0.65 & 12.3 / 8.7 \\
PoderData & 30 Sep--2 Oct & 4,000 & 1.5 & 44.8 & 42.8 & 1.99 & +3.86 & 1.32 & 8.7 / 7.9 \\
AtlasIntel & 27 Sep--2 Oct & 4,945 & 1.0 & 47.0 & 44.1 & 2.90 & +4.77 & 1.30 & 15.0 / 7.9 \\
Datafolha & 2--3 Oct & 4,006 & 2.0 & 45.5 & 42.4 & 3.03 & +4.90 & 1.32 & 12.6 / 8.7 \\
CNT/MDA & 30 Sep--2 Oct & 2,007 & 2.2 & 47.8 & 42.2 & 5.66 & +7.53 & 1.55 & 8.3 / 7.9 \\
\midrule
Mean, 8 eve polls &  & -- & -- & 45.1 & 44.3 & 0.80 & +2.67 & 0.82 & -- \\
Poll mean B2 &  & -- & -- & 44.7 & 42.5 & 2.12 & +3.99 & 1.43 & -- \\
Claude (final) &  & -- & -- & 45.1 & 45.9 & $-$0.80 & +1.07 & 0.48 & -- \\
ChatGPT (final) &  & -- & -- & 45.0 & 44.6 & 0.40 & +2.27 & 0.74 & -- \\
Gemini (final) &  & -- & -- & 44.5 & 41.7 & 2.80 & +4.67 & 1.71 & -- \\
\bottomrule
\end{tabular}%
}
\par\smallskip
{\footnotesize $^{*}$ The field dates of the Futura poll are reported inconsistently (Appendix~\ref{app:eve}). Mean, 8 eve polls: simple mean of the harmonized shares. Poll mean B2: mean of the latest poll of each institute (PRIMARY set). The assistants' forecasts are those of 4 October, 02:00 (Table~\ref{tab:final}).}
\end{table}

\begin{figure}[!htbp]
\centering
\includegraphics[width=\textwidth]{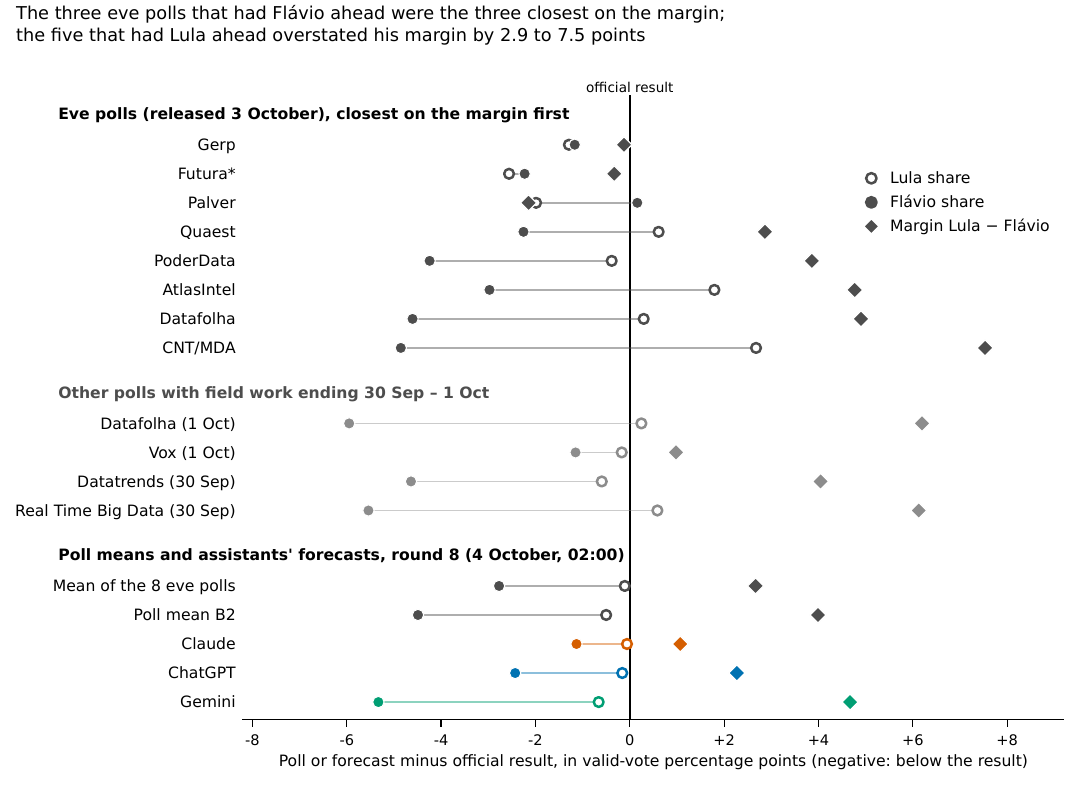}
\caption{Error of the polls released on 3 October (eve polls), of four other late polls, and of the poll means and the assistants' final forecasts, relative to the official result. Hollow circles: Lula's valid-vote share; filled circles: Flávio's; diamonds: the margin Lula $-$ Flávio ($+$: Lula's margin overstated). Eve polls are ordered by absolute margin error; B2 is the mean of the latest poll of each institute; the other late polls are those of the PRIMARY set with field work ending on 30 September or 1 October that were not released on 3 October. $^{*}$The field dates of the Futura poll are reported inconsistently (Appendix~\ref{app:eve}).}
\label{fig:polls}
\end{figure}

\textbf{How the assistants weighted them.} In its final round Claude gave the eight eve polls 77\% of its total poll weight and ChatGPT gave them 64\%. The three polls with Flávio ahead received 20.2\% and 22.5\% of the total, that is, 26\% and 35\% of the weight of the eve polls, against 37.5\% under equal weights. Among the eve polls Claude's weights ranged from 4.8\% (Gerp) to 15.0\% (AtlasIntel), and ChatGPT's from 5.9\% to 8.7\%. Table~\ref{tab:decomp} applies each assistant's final-round weights to the polls in its file with no other adjustment. This selected-and-weighted estimate put Flávio at 43.41\% (Claude) and 43.33\% (ChatGPT), against 42.54\% for B2, 45.9\% and 44.6\% in their final forecasts, and 47.03\% officially. It left margin errors of 3.60 and 3.48 points, against 3.99 for B2 and 1.07 and 2.27 for the final forecasts. Along this reconstruction path, the change from B2 to each assistant's selected-and-weighted poll estimate corresponds to 13\% (Claude) and 30\% (ChatGPT) of the reduction in absolute margin error between B2 and the final recorded forecast. These are descriptive path ratios, not causal contributions of weighting alone: the first step also changes the poll set, and the remaining discrepancy can include documented adjustments (Table~\ref{tab:premises}), source and conversion differences, rounding and retrospective reconstruction. The calculation uses our harmonized shares and the weights written in the final-round inventory, rather than a component ablation of the original forecasting code.

\begin{table}[!htbp]
\centering
\small
\caption{Descriptive path from the B2 poll mean to the final recorded forecast: each assistant's own final-round poll weights applied to the polls in its file without any other adjustment (``selected polls, own weights''), compared with the B2 poll mean and with the assistant's final recorded forecast (4 October, 02:00). The first step changes the poll set as well as the weights, and the remaining discrepancy is not attributed to any single adjustment; this is not an ablation of the assistants' code. Valid-vote percentages; margin is Lula $-$ Flávio; $|$margin error$|$ and MAE$_7$ in points. The estimates use our conversion to valid votes and the weights written in each assistant's poll file; Gemini's file has no weights.}\label{tab:decomp}
\vspace{3pt}
\begin{tabular}{L{6.4cm}rrrrr}
\toprule
Estimate & Lula & Flávio & Margin & $|$Margin err.$|$ & MAE$_7$ \\
\midrule
Official result & 45.16 & 47.03 & $-$1.87 & -- & -- \\
\midrule
Latest poll of each institute (B2) & 44.66 & 42.54 & 2.12 & 3.99 & 1.43 \\
\midrule
Claude: selected polls, own weights (16 polls) & 45.14 & 43.41 & 1.73 & 3.60 & 1.04 \\
Claude: final recorded forecast & 45.10 & 45.90 & $-$0.80 & 1.07 & 0.48 \\
\midrule
ChatGPT: selected polls, own weights (14 polls) & 44.94 & 43.33 & 1.61 & 3.48 & 1.12 \\
ChatGPT: final recorded forecast & 45.00 & 44.60 & 0.40 & 2.27 & 0.74 \\
\bottomrule
\end{tabular}
\end{table}

\textbf{What this does and does not show.} Eight polls from one election do not rank institutes. The institutes whose eve polls had Flávio ahead had mostly shown the same earlier: both earlier Gerp polls of our set (16 and 28 September) and two of the three earlier Futura polls (23 and 29 September) had him ahead, and both earlier Palver polls had the two tied, whereas all 8 earlier polls of the five institutes whose eve poll had Lula ahead had shown Lula ahead. This is consistent with persistent differences between institutes (house effects) as well as with a better reading of late movement, and our data cannot separate the two. Counts of polls with Flávio ahead also depend on the inventory. A retrospective press compilation published on 4 October reports five polls with Lula ahead and three with Flávio ahead \citep{eve_exame}, whereas a six-institute comparison by another outlet reports a single poll with Flávio ahead \citep{gazeta_six}. These press inventories should not be treated as identical to our investigated set or as independent evidence of publication before the forecast cutoff. The polls also differ in mode, sample, weighting and field dates, and Futura's field dates are reported inconsistently; if Futura is left out, Gerp and Palver remain the two polls closest on the margin.

\subsection{What the market prices said about the outcomes that occurred}
\begin{figure}[!htbp]
\centering
\includegraphics[width=0.92\textwidth]{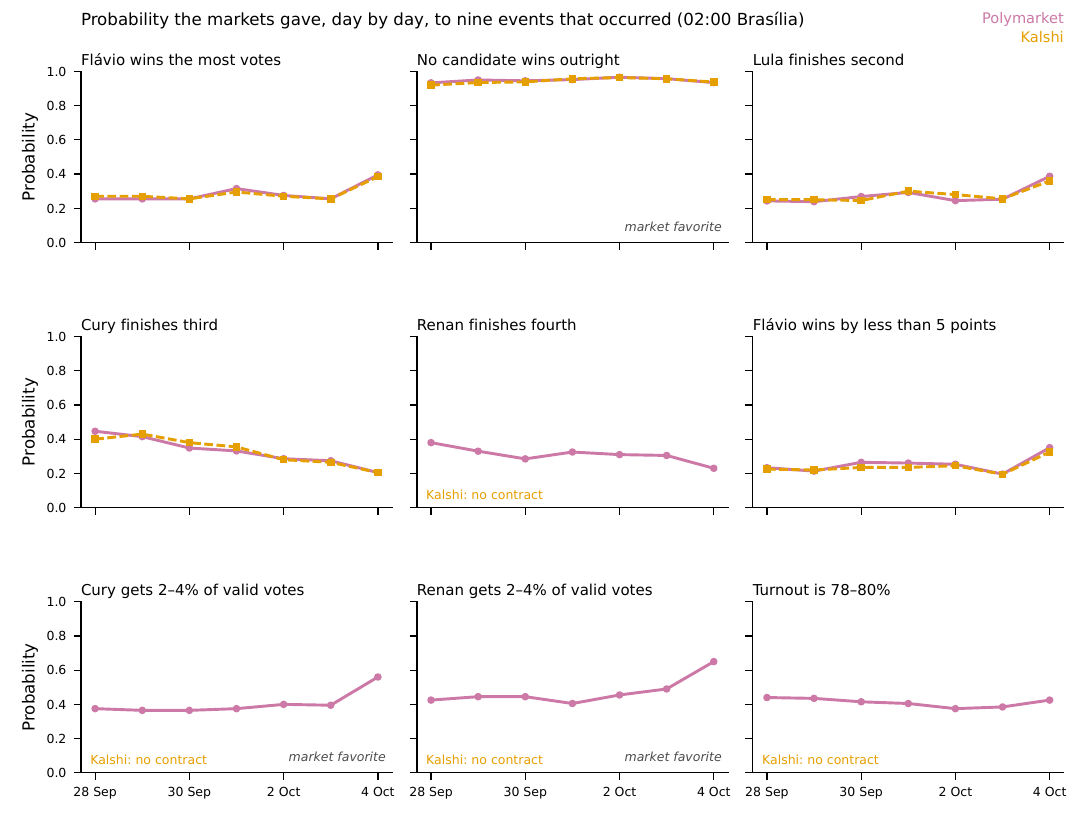}
\caption{Probability that each market gave, at the 02:00 Brasília target on each day, to nine events that occurred (``No candidate wins outright'' is one minus the price of the outright-win contract). Polymarket (solid) and Kalshi (dashed) where both list the contract; the values are the recorded contract prices, not normalized across contracts. ``Market favorite'' marks the events in which the realized outcome had the highest price among the alternatives of the event on 4 October (a price above 0.5 for the binary event). The vote-share events of Lula and Flávio are not shown: their realized bins are open-ended in the base events (Lula 44\%+, Flávio 39\%+) or belong to ``higher strikes'' events that were priced on only 2 (Lula) and 6 (Flávio) of the seven days; they are included in Table~\ref{tab:market}.}
\label{fig:markets}
\end{figure}

On the last day (02:00 on 4 October) the markets gave the outcomes that occurred probabilities of 0.395 and 0.385 for Flávio winning the most votes (Polymarket, Kalshi), 0.387 and 0.360 for Lula second, 0.205 and 0.205 for Cury third, 0.230 for Renan fourth (Polymarket only), 0.350 and 0.325 for Flávio winning by less than 5 points, and 0.560 and 0.650 for the 2--4\% bins of Cury and Renan (Polymarket only; Figure~\ref{fig:markets}). Of the 16 events with several mutually exclusive contracts that were completely priced on that day (4 on Kalshi, 12 on Polymarket), the highest-priced contract resolved to yes in 5, all of them vote-share events on Polymarket (the 2--4\% bins of Cury and Renan, the open-ended bins ``44\%+'' for Lula and ``39\%+'' for Flávio, and the 44--47\% bin for Lula). It resolved to no in the 10 events on the first-round winner, second to fourth place, the margin of victory and turnout, and in Polymarket's ``higher strikes'' event on Flávio's vote share (favorite 42--45\%; the result fell in the 45--48\% bin). For the first-round winner, second place and margin of victory this was so on each of the seven days on both platforms; for third place, on each day on Kalshi and on 6 of seven days on Polymarket (Table~\ref{tab:market}). The probability given to Cury finishing third fell from 0.447 (Polymarket) and 0.400 (Kalshi) on 28 September to 0.205 and 0.205 on 4 October. The catalog reports lower cumulative volumes for several vote-share, place and turnout contracts than for the headline contracts (Appendix~\ref{app:vol}, Table~\ref{tab:vol}). Kalshi volume is reported in contracts and Polymarket volume in US dollars. These cumulative figures alone do not establish liquidity at a pre-election cutoff; observation age, spreads and period-specific volume require separate consideration.

\begin{table}[!htbp]
\centering
\small
\caption{Market prices at 02:00 Brasília against the official result, by event type (28 September to 4 October). Contract-days are priced contract-days; mean Brier and log loss are over contract-days, with the outcome from our resolution of each contract. For events with several mutually exclusive contracts that were completely priced on a day (partition-days), prices are normalized to sum to one within the event and scored by the multi-class Brier score; the last column counts the days on which the highest-priced contract resolved to yes. Log loss clips prices to $[0.001,0.999]$; the Brier scores are not clipped. The rows sum to 131 contracts and 871 priced contract-days (88 and 580 on Polymarket; 43 and 291 on Kalshi). These totals refer to the first-round scoring set (Section~\ref{sec:data-markets}), not to all records collected or checked in the source packages.}\label{tab:market}
\vspace{3pt}
\resizebox{\ifdim\width>\textwidth\textwidth\else\width\fi}{!}{%
\begin{tabular}{llrrrrrrr}
\toprule
Platform & Event type & Contr. & \shortstack{Contr.-\\days} & Brier & \shortstack{Log\\loss} & \shortstack{Partition-\\days} & \shortstack{Multi-class\\Brier} & \shortstack{Favorite\\= yes (days)} \\
\midrule
Polymarket & First-round winner & 12 & 84 & 0.086 & 0.212 & 7 & 1.024 & 0/7 \\
Polymarket & Second place & 6 & 42 & 0.175 & 0.433 & 7 & 1.050 & 0/7 \\
Polymarket & Third place & 6 & 42 & 0.127 & 0.344 & 7 & 0.763 & 1/7 \\
Polymarket & Fourth place & 12 & 84 & 0.057 & 0.167 & 7 & 0.686 & 2/7 \\
Polymarket & Margin of victory & 9 & 63 & 0.102 & 0.274 & 7 & 0.912 & 0/7 \\
Polymarket & Outright first-round win & 1 & 7 & 0.003 & 0.053 & -- & -- & -- \\
Polymarket & Runoff qualification & 5 & 35 & 0.000 & 0.012 & -- & -- & -- \\
Polymarket & Lula vote share & 11 & 47 & 0.049 & 0.190 & 9 & 0.263 & 9/9 \\
Polymarket & Flávio vote share & 11 & 71 & 0.071 & 0.227 & 13 & 0.385 & 7/13 \\
Polymarket & Cury vote share & 5 & 35 & 0.106 & 0.333 & 7 & 0.532 & 3/7 \\
Polymarket & Renan vote share & 5 & 35 & 0.080 & 0.276 & 7 & 0.406 & 7/7 \\
Polymarket & Turnout (percent bins) & 5 & 35 & 0.111 & 0.351 & 7 & 0.570 & 2/7 \\
\midrule
Kalshi & First-round winner & 6 & 42 & 0.173 & 0.429 & 7 & 1.026 & 0/7 \\
Kalshi & Second place & 6 & 42 & 0.176 & 0.439 & 7 & 1.033 & 0/7 \\
Kalshi & Third place & 6 & 42 & 0.126 & 0.348 & 7 & 0.755 & 0/7 \\
Kalshi & Margin of victory & 10 & 70 & 0.093 & 0.252 & 7 & 0.922 & 0/7 \\
Kalshi & Outright first-round win & 1 & 7 & 0.003 & 0.058 & -- & -- & -- \\
Kalshi & Runoff qualification & 5 & 35 & 0.000 & 0.012 & -- & -- & -- \\
Kalshi & Turnout (number of voters) & 9 & 53 & 0.024 & 0.124 & -- & -- & -- \\
\bottomrule
\end{tabular}%
}
\par\smallskip
{\footnotesize Average scores over contract-days mix many contracts priced near zero and are not comparable across event types. The Lula and Flávio vote-share contracts belong to two Polymarket events each (a base event and a ``higher strikes'' event, complete on 2 and 6 of seven days), so partition-days exceed seven. No multi-class partition score is reported for runoff qualification, outright win or turnout measured by number of voters. Runoff-qualification contracts are not mutually exclusive; outright victory is represented by a single binary contract; and the voter-count contracts are nested thresholds (at least a given number of votes cast, according to their rule text), not a mutually exclusive and exhaustive partition. Their binary contract scores are reported in the table. Partition scores are normalized over the collected contracts of each event: in Kalshi's third-place event the uncollected contracts carried between 2.8\% and 12.9\% of the summed prices on each day at the 05:00 reading, and at most 0.9\% in the other place, margin and runoff-qualification events (Appendix~\ref{app:ver}).}
\end{table}

\subsection{Revisions and combinations}
The assistants differed in how much they revised. The cumulative absolute change of the margin forecast over the seven steps was 4.1 points for Claude, 2.9 for ChatGPT, 0.8 for Gemini and 2.0 for the poll mean; Gemini's margin forecast was unchanged in 4 of seven steps. Only Claude's margin forecast ever pointed to Flávio finishing first (rounds 1, 2 and 8). On 4 October, Claude raised P(Flávio first) by 0.17, ChatGPT by 0.04 and Gemini by 0.001, while Polymarket and Kalshi raised it by 0.14 and 0.13. Claude's premises file documents a revision of its poll trend on that day, and the markets' move coincided with the release of the final polls of 3 October; we have not tested whether these are related.

Equal-weight combinations (a post hoc illustration, with no fitted weights) did not improve on the best single forecaster. Over rounds 3--8 the mean of the three assistants had a Brier score of 0.453 and the mean of all five forecasters 0.475, against 0.322 for Claude alone over the same rounds. For the Brier score with equal weights and common dates, a combined forecast cannot score worse than the average of its members' scores, because the score is convex in the probability, but it can score worse than the best member. Over rounds 2--8 the mean of the two markets scored 0.515 (the two markets alone, 0.513 and 0.516) and the mean of Claude and the two markets 0.440, against 0.309 for Claude alone.

\subsection{Sensitivity}\label{sec:sens}
Reading the markets at 05:00 Brasília instead of 02:00 changes little: across the 871 priced contract-days of the scoring set the median absolute difference in price is 0.000, the 90th percentile 0.013 and the maximum 0.097, and 89\% of differences are at most one percentage point (over the 899 contract-days of the collected set, which include the election-winner contracts, 0.000, 0.013, 0.097 and 89\%); for Flávio first the maximum difference is 0.015. The mean Brier score for P(Lula first) is 0.509 (Polymarket) and 0.515 (Kalshi) at 05:00, against 0.513 and 0.516 at 02:00. The poll baseline B2 had a mean MAE$_7$ of 1.89, 1.87 and 1.86 and a mean margin error of 4.46, 4.22 and 4.65 for the PRIMARY, STRICT and ALL poll sets, so the conclusions do not depend on whether entries found only in Gemini's file are excluded.

\textbf{Availability of polls.} The B2 baseline is a retrospective benchmark (Section~\ref{sec:baselines}). Two alternative availability rules move it little (Table~\ref{tab:avail}; point estimates only). Requiring field work to have ended at least two days before the delivery, a conservative proxy that also drops polls that were public, gives a mean MAE$_7$ of 1.99 and a mean margin error of 4.57 over the eight rounds, against 1.89 and 4.46 for the main rule. Excluding from round 7 the four eve polls whose field work ended on 2 October (AtlasIntel, CNT/MDA, Gerp and PoderData) and which were released on 3 October, after the delivery, gives 1.91 and 4.43; in round 7 the margin error is then 4.31 instead of 4.54, so including those polls raised the baseline's error in that round. Neither rule is a publication-time audit: the release time of every other poll is unknown.

\begin{table}[!htbp]
\centering
\footnotesize
\caption{Sensitivity of the B2 poll mean (PRIMARY set; point estimates) to the rule that decides which polls are available at a delivery on day $D$. Institutes: number of institutes averaged in rounds 7 and 8. MAE$_7$ and margin error are absolute errors in points, as means over the eight rounds and in rounds 7 and 8. The third rule excludes from round 7 the four polls with field work ending on 2 October that were released on 3 October (AtlasIntel, CNT/MDA, Gerp, PoderData); the release time of other polls is unknown. Neither rule is a publication-time audit.}\label{tab:avail}
\vspace{3pt}
\resizebox{\ifdim\width>\textwidth\textwidth\else\width\fi}{!}{%
\begin{tabular}{L{4.4cm}crrrrrr}
\toprule
Rule & \shortstack{Institutes\\R7 / R8} & \shortstack{Mean\\MAE$_7$} & \shortstack{Mean\\margin err.} & \shortstack{MAE$_7$\\R7} & \shortstack{Margin\\err. R7} & \shortstack{MAE$_7$\\R8} & \shortstack{Margin\\err. R8} \\
\midrule
Main rule: field end $\le D-1$ & 17 / 17 & 1.89 & 4.46 & 1.59 & 4.54 & 1.43 & 3.99 \\
Two-day lag: field end $\le D-2$ & 16 / 17 & 1.99 & 4.57 & 1.80 & 4.31 & 1.59 & 4.54 \\
Main rule without the eve polls released after the delivery & 16 / 17 & 1.91 & 4.43 & 1.80 & 4.31 & 1.43 & 3.99 \\
\bottomrule
\end{tabular}%
}
\end{table}

\textbf{Observation times and truncation.} Dropping 29 September from the comparison does not change the ordering of the five sources (Section~\ref{sec:res-prob}). For the contracts that enter E1 and E2 the last Kalshi candle ended at the target time on every day (age 0 h; largest bid--ask spread 0.04 for the Flávio and Lula contracts and 0.017 for the outright-win contract), and the Polymarket points were stamped 15 to 26 seconds after it; the ages reported in Section~\ref{sec:data-markets} concern the other contracts. The floor of the logarithmic score does not bind for any assistant or market on E1 or E2. In the contract-level market scores it applies to the 123 of the 871 priced contract-days of the scoring set at 02:00 that are priced below 0.001 (the lowest price is 0.0005; none is above 0.999); moving the floor between 0.0001 and 0.01 changes the mean log loss of any event type in Table~\ref{tab:market} by at most 0.008. The Brier scores are not truncated.

\section{Discussion}
\textbf{One outcome.} In this data set, the ordering by mean probability assigned to the realized first-place finisher coincides with the ordering by the reported mean probability scores (Table~\ref{tab:prob}); this is not an identity. For Flávio first, the mean Brier score is $(1-\bar p_F)^2+\operatorname{Var}_n(p_F)$, whereas mean logarithmic loss is $-n^{-1}\sum_r\ln p_{F,r}$. These formulas use the probability values actually scored, including any stated truncation. On the same dates, a forecaster assigning a higher probability to the realized outcome on every day necessarily scores better. These scores describe this election and do not establish calibration, skill or superior information. The eight rounds add little independent information because forecasts are persistent and round 2 repeats round 1.

\textbf{Shared inputs.} The polls were the main common input, and their final-round mean was off by 4.49 points on Flávio. All three assistants' errors were highly correlated with the poll mean's errors, most clearly on the leaders. Claude and ChatGPT documented adjustments that moved their forecasts toward the result; Gemini's forecast tracked the polls more closely. The documented adjustments differ in kind (Table~\ref{tab:premises}), and our data cannot identify their separate contributions. The high pooled correlations describe a similar pattern of deviations across repeated candidate--round observations; they do not establish how much error was causally inherited from the polls. The equal-weight combinations did not outperform the best individual assistant on the reported dates, but this comparison does not identify shared poll inputs as the cause.

\textbf{Polls.} On the eve of the election the polls split into five with Lula ahead and three with Flávio ahead, and the split coincided with closeness to the margin. Because the institutes whose polls favored Flávio had mostly done so before, the data are consistent with persistent differences between institutes, and they do not show that those institutes detected a late movement. The mean of the eve polls had a smaller margin error (2.67 points) than the B2 mean (3.99), which also holds older polls, and a larger one than Claude and ChatGPT in the final round (1.07 and 2.27). In this reconstruction, most of the reduction in absolute margin error lies in the remaining discrepancy between the selected-and-weighted poll estimate and the final recorded forecast. The decomposition does not identify which model adjustment caused that discrepancy or establish that the same reconstruction would help in another election.

\textbf{Markets.} The two markets agreed closely with each other and still favored Lula in the final primary observations targeted at 02:00 Brasília on 4 October. At that last observation, the favorites for the evaluated order-of-finish, margin and turnout events did not match the reference outcomes, whereas no outright winner and most vote-share events did (Table~\ref{tab:market}). This statement concerns the sampled pre-voting observations, not the rest of election day or the closing prices. The catalog reports lower cumulative volumes for several vote-share, place and turnout contracts than for the headline contracts, public reports describe access restrictions in Brazil, and the prices come from transcribed API readings observed near, not exactly at, the targets. The comparisons are conditional on the accuracy of the transcriptions, and we do not interpret these prices as calibrated probabilities.

\textbf{Provenance as a result.} Part of what we learned concerns the inputs rather than the forecasts. One assistant's poll inventory contained entries that were not corroborated by the other inventories or by the sources examined, together with placeholder-like registry numbers; another assistant's forecasts could only be recovered in part. When assistants are used to collect evidence, each item needs a verifiable source, and deliveries need to be logged with timestamps at the time they are made.

\textbf{Limitations.} (i) One election and one outcome; no inference on skill or calibration. (ii) The rounds are autocorrelated and two events are compared. (iii) The delivery times differ from the market targets (by up to 24 minutes, and by 5.7 hours for Claude's round 3), and the market observations are near-cutoff and vary in age across contracts. (iv) The assistants' names and versions are as reported by the authors. (v) The standardized files are reports written after the deliveries, on election day; only Claude's could be compared with a contemporaneous register, ChatGPT's numbers were recovered from the conversation context, and Gemini's has no provenance record. (vi) The market data are transcriptions of API responses, not the responses themselves, and the comparisons are conditional on their accuracy; the scoring set excludes contracts on other names, placeholder outcomes and the unresolved election-winner contracts, partition scores are normalized over the collected contracts of each event, the E1 index normalizes two prices, and the resolution is by rule, not by the platforms' settlement. (vii) Public reports describe access restrictions in Brazil; their effect on the prices is not measured. (viii) The reference result was taken from the standardized evaluation request and press reports, not from a primary TSE extraction. (ix) The baselines are retrospective benchmarks built from polls collected by the assistants, a set that is not independent of them, selected by field-completion date and not by verified publication time; B4 is exploratory and post hoc, and the bootstrap is a non-predictive contrast. (x) The poll-level comparison rests on eight polls of one election, whose figures were entered from press reports and, for two of them, checked against the institutes' own reports (the field dates of Futura, and the margin of error and Lula's share of Palver, differ between reports, and Palver's adopted figures are total-vote intentions); comparisons with reported margins of error are descriptive threshold comparisons; polls differ in mode and weighting, which we did not model; and the selected-and-weighted reconstruction is approximate and descriptive. (xi) The forecasts were requested through the assistants' chat interfaces, using the personal accounts of one of the authors. Account-level context, such as saved memories, personalization settings, earlier conversations and location, may have influenced the responses even though the requests did not refer to it; these settings were not part of the analyzed records, and their influence cannot be assessed.

\section{Conclusion}
For this election, all three assistants' final recorded point forecasts underestimated Flávio Bolsonaro's reference share. Claude's final margin estimate was closest, followed by ChatGPT and Gemini. The reported mean first-place probability scores were worse than a fixed 50:50 reference over each forecaster's available dates, although individual daily forecasts sometimes scored better. The three eve polls with Flávio ahead were closest on the margin within the investigated inventory; this does not establish institute skill or detection of late movement. The selected-and-weighted reconstruction and the remaining forecast discrepancy describe one path from a benchmark to a recorded forecast, not a causal ablation. The market comparisons are conditional on the accuracy of transcribed historical records and are affected by unequal observation times and freshness. The practical requirements for a stronger study are contemporaneous delivery logs, externally verifiable inputs, publication-time information cutoffs, clearly defined events and price objects, and a complete reproducible analysis archive. The present case does not establish calibration or general superiority of any assistant or market.

\section*{Declarations}\label{sec:decl}
\textbf{Use of AI tools and verification by the authors.} Claude (Anthropic), one of the three assistants evaluated, assisted with the analysis code, the verification scripts and the drafting of this manuscript; drafts were reviewed with GPT-6 Astra and GPT-6.1 Sol (OpenAI). The headline metrics (error by label, margin error, mean absolute error over the seven labels, number of labels inside the 95\% interval and the Brier score of P(Lula first)) were specified by the authors, before the result was known, in a documentation request sent identically to the three assistants. Each assistant computed its own values, and our recomputation from the delivered files reproduces them (Section~\ref{sec:selfrep}); the interval score and the logarithmic score are supplementary and give the same ordering of the three assistants. The authors verified the data and the evaluation of the three assistants' forecasts. Every number in the text and tables is generated from the result files and re-computed by a separate script (script 10). No AI tool is listed as an author; the authors are responsible for the content.

\textbf{Funding.} This work was supported by the National Council for Scientific and Technological Development (CNPq; grant no.~302530/2022-3), Instituto Kunumi, and BTG Pactual.

\textbf{Data and code availability.} The code and data are publicly available at \url{https://github.com/graphs4ai/brazil-2026-ai-election-forecasts}. The code is released under the MIT License and the data under the CC0 1.0 Universal public-domain dedication; third-party material transcribed in the data (press reports, official results, market API responses and the assistants' outputs) keeps its original terms. The repository contains the assistants' packages as delivered (standardized files, available source records and the assistants' own code; the assistants' written reports are not included), the two market packages with the transcribed API records and their inventories, the market-data collector, analysis scripts 01--08 with their execution instructions, and the derived tables that these scripts write: the poll inventories and harmonization audit, the market catalog, observations and resolution, the consistency checks and the scores. Running scripts 01--08 on the repository, in the order given in Appendix~\ref{app:repro}, reproduces the derived tables byte for byte. Scripts 09 and 10, which write and check the text and tables of this manuscript, are not part of the repository.

\textbf{Ethics.} The study uses public data and no human subjects.

\bibliographystyle{plainnat}
\bibliography{refs}

\appendix
\section{Provenance audit of the poll inventories}\label{app:prov}
\begin{table}[H]
\centering
\small
\caption{Provenance audit of the poll inventories by assistant. Registry: TSE registration number given; placeholder-like: sequential or round pattern (e.g.\ BR-01234/2026); link: source address with a page path, with only a home page, or none. The last column is the range of the sum of the seven reported shares (percent) before conversion to valid votes.}\label{tab:pollaudit}
\vspace{3pt}
\resizebox{\ifdim\width>\textwidth\textwidth\else\width\fi}{!}{%
\begin{tabular}{lrrrrrrr}
\toprule
Assistant & Rows & Registry given & Placeholder-like & Link with path & Home page only & No link & Sum of 7 labels \\
\midrule
ChatGPT & 31 & 20 & 0 & 12 & 0 & 19 & 85.0--101.0 \\
Claude & 34 & 16 & 0 & 34 & 0 & 0 & 85.5--100.5 \\
Gemini & 11 & 11 & 10 & 0 & 11 & 0 & 85.0--100.0 \\
\bottomrule
\end{tabular}%
}
\end{table}

\begin{table}[H]
\centering
\footnotesize
\caption{Entries of Gemini's poll inventory against the matching poll in the Claude and ChatGPT files (matched by institute and field end within one day). Registry: TSE number as written in each file; ``--'' when the other files give none. ``Max. diff.'' is the largest difference in the valid-vote share of any of the seven labels (points). All registry numbers of Gemini's file are as delivered.}\label{tab:gemini}
\vspace{3pt}
\resizebox{\ifdim\width>\textwidth\textwidth\else\width\fi}{!}{%
\begin{tabular}{L{2.1cm}lrlL{2.5cm}lrrl}
\toprule
\shortstack{Gemini\\entry} & \shortstack{Field\\end} & $n$ & \shortstack{Registry\\(Gemini)} & \shortstack{Matched poll\\(Claude)} & \shortstack{Registry\\(other)} & \shortstack{$n$\\(other)} & \shortstack{Max.\\diff.} & Shares \\
\midrule
BTG/Nexus & 20/09 & 2,000 & BR-06789/2026 & Nexus/BTG (20/09) & BR-00485/2026 & 2,006 & 0.0 & agrees \\
Quaest & 21/09 & 2,000 & BR-05678/2026 & Quaest (20/09) & -- & 2,004 & 0.0 & agrees \\
AtlasIntel & 22/09 & 5,000 & BR-04567/2026 & AtlasIntel (22/09) & BR-04739/2026 & 5,015 & 0.1 & agrees \\
Datafolha & 23/09 & 2,556 & BR-01234/2026 & Datafolha (23/09) & -- & 2,002 & 0.0 & agrees \\
Palver & 23/09 & 1,500 & BR-02345/2026 & Palver (23/09) & -- & 5,000 & 0.0 & agrees \\
RealTime Big Data & 23/09 & 2,000 & BR-03456/2026 & Real Time Big Data (23/09) & -- & 2,000 & 0.0 & agrees \\
Futura & 24/09 & 1,000 & BR-07890/2026 & Futura (23/09) & BR-05268/2026 & 2,000 & 2.9 & differs \\
IPEC & 27/09 & 2,000 & BR-08901/2026 & -- & -- & -- & -- & none \\
Parana Pesquisas & 27/09 & 2,020 & BR-09012/2026 & -- & -- & -- & -- & none \\
Datafolha Vespera & 02/10 & 2,884 & BR-09999/2026 & Datafolha (01/10) & BR-08039/2026 & 2,506 & 0.7 & differs \\
Quaest Vespera & 02/10 & 2,000 & BR-09998/2026 & Quaest (03/10) & BR-02197/2026 & 3,702 & 3.8 & differs \\
\bottomrule
\end{tabular}%
}
\end{table}

\section{Polls released on the eve of the election: published figures and sources}\label{app:eve}
\begin{table}[H]
\centering
\footnotesize
\caption{The eight polls released on Saturday 3 October 2026: identification as given in the reports consulted on 6 October 2026. Field work, sample size ($n$), reported margin of error (MoE, points) and TSE registry number as published; for AtlasIntel and CNT/MDA they were also checked against the institute's own report. No registry number was checked in the TSE system. The sample sizes in the assistants' files agree with these for all eight polls.}\label{tab:evesrc}
\vspace{3pt}
\begin{tabular}{L{1.8cm}L{2.1cm}rrL{2.35cm}L{2.6cm}L{2.85cm}}
\toprule
Poll & Field work (as reported) & $n$ & MoE & TSE registry & Sources & Note \\
\midrule
AtlasIntel & 27 Sep--2 Oct & 4,945 & 1.0 & \mbox{BR-00999/2026} & \citep{atlas_report20261003,atlas_p360,atlas_terra} & checked against the institute's report, whose cover gives a release embargo until 22:00 on 3 October \\
CNT/MDA & 30 Sep--2 Oct & 2,007 & 2.2 & \mbox{BR-04756/2026} & \citep{cntmda_report20261003,cntmda_exame,cntmda_gazeta,cntmda_poder360} & checked against the institute's report \\
Datafolha & 2--3 Oct & 4,006 & 2.0 & \mbox{BR-01708/2026} & \citep{datafolha_terra,datafolha_cc} & one report says the field work took place on 3 October only \\
Futura & 25--29 Sep or 2--3 Oct & 2,000 & 2.2 & \mbox{BR-02431/2026} & \citep{futura_cnn,eve_exame} & field dates differ between reports (25--29 Sep in one, 2--3 Oct in another) \\
Gerp & 30 Sep--2 Oct & 2,400 & 2.0 & \mbox{BR-00509/2026} & \citep{gerp_exame,gerp_cnn} &  \\
Palver & 30 Sep--3 Oct & 5,000 & 2.4 & \mbox{BR-00198/2026} & \citep{palver_exame,palver_cc,palver_gazeta} & one report gives a margin of error of 4 points and one gives Lula 44\%; the adopted shares are total-vote intentions (next table) \\
PoderData & 30 Sep--2 Oct & 4,000 & 1.5 & \mbox{BR-03519/2026} & \citep{poderdata_p360,poderdata_exame} &  \\
Quaest & 2--3 Oct & 3,702 & 2.0 & \mbox{BR-02197/2026} & \citep{quaest_exame,quaest_metropoles} &  \\
\bottomrule
\end{tabular}
\end{table}

\begin{table}[H]
\centering
\small
\caption{Published leader percentages of the eight eve polls against the harmonized composition of Table~\ref{tab:eve}. Base: denominator of the published figures. Published shares: Lula / Flávio as adopted from the cited reports (rounded). Harmonized: shares obtained from the assistants' poll files by the seven-label renormalization (Section~\ref{sec:data-polls}). Margin err. is computed from the published figures only for the seven rows reported in valid votes: the published Lula minus Flávio margin minus the reference margin ($+$: Lula's margin overstated). At the displayed precision, these errors differ from the harmonized ones by at most 0.04 points and preserve the relative order of those seven polls; the published and harmonized leader shares of these polls differ by less than 0.5 points. The Palver entry is omitted from this check pending verification of its denominator: the adopted 43.0 / 47.0 figures are described as total-vote intentions, the cited reports put blank, null or no vote and undecided below 1\% each, and no error against the valid-vote reference is computed from them. With the 44\% for Lula given in one report, Palver's harmonized margin error would remain the third smallest.}\label{tab:evepct}
\vspace{3pt}
\begin{tabular}{L{1.9cm}L{3.2cm}cccc}
\toprule
Poll & Base & \shortstack{Published shares\\(Lula / Flávio)} & \shortstack{Harmonized\\(Lula / Flávio)} & \shortstack{Margin err.\\(published)} & \shortstack{Margin err.\\(harmonized)} \\
\midrule
AtlasIntel & Valid votes & 47.0 / 44.1 & 47.0 / 44.1 & +4.77 & +4.77 \\
CNT/MDA & Valid votes & 47.8 / 42.1 & 47.8 / 42.2 & +7.57 & +7.53 \\
Datafolha & Valid votes & 45.0 / 42.0 & 45.5 / 42.4 & +4.87 & +4.90 \\
Futura & Valid votes & 42.6 / 44.8 & 42.6 / 44.8 & $-$0.33 & $-$0.33 \\
Gerp & Valid votes & 44.0 / 46.0 & 43.9 / 45.9 & $-$0.13 & $-$0.12 \\
Palver & Total-vote intentions & 43.0 / 47.0 & 43.2 / 47.2 & -- & $-$2.15 \\
PoderData & Valid votes & 45.0 / 43.0 & 44.8 / 42.8 & +3.87 & +3.86 \\
Quaest & Valid votes & 46.0 / 45.0 & 45.8 / 44.8 & +2.87 & +2.87 \\
\bottomrule
\end{tabular}
\end{table}

\clearpage
\section{All polls of the primary set ranked by margin error}\label{app:rank}
\begin{table}[H]
\centering
\footnotesize
\caption{All 37 polls of the PRIMARY set, ranked by absolute margin error (1 = closest to the official margin). $^{\dagger}$ Released on 3 October (Table~\ref{tab:eve}). Field end is the date in the assistants' files. Lula and Flávio: harmonized valid-vote shares; margin err.: poll margin minus official margin ($+$: Lula's margin overstated); MAE$_7$: mean absolute error over the seven labels. Used by: assistants whose poll file contains the poll.}\label{tab:rank}
\vspace{3pt}
\resizebox{\ifdim\width>\textwidth\textwidth\else\width\fi}{!}{%
\begin{tabular}{rlrrrrrrl}
\toprule
Rank & Poll & Field end & $n$ & Lula & Flávio & Margin err. & MAE$_7$ & Used by \\
\midrule
1 & Gerp$^{\dagger}$ & 2 Oct & 2,400 & 43.9 & 45.9 & $-$0.12 & 0.77 & Claude, ChatGPT \\
2 & Gerp & 28 Sep & 2,400 & 42.0 & 44.0 & $-$0.13 & 1.77 & Claude, ChatGPT \\
3 & Futura & 23 Sep & 2,000 & 40.5 & 42.7 & $-$0.24 & 2.57 & Claude \\
4 & Futura$^{\dagger}$ & 3 Oct & 2,000 & 42.6 & 44.8 & $-$0.33 & 1.37 & Claude, ChatGPT \\
5 & Vox & 1 Oct & 2,100 & 45.0 & 45.9 & +0.98 & 0.82 & Claude, ChatGPT \\
6 & Futura & 29 Sep & 2,000 & 41.6 & 44.5 & $-$1.08 & 1.75 & Claude, ChatGPT \\
7 & Verita & 25 Sep & 40,500 & 44.7 & 45.1 & +1.38 & 0.69 & Claude \\
8 & Palver & 23 Sep & 5,000 & 43.9 & 43.9 & +1.87 & 1.84 & Claude, ChatGPT, Gemini \\
8 & Palver & 28 Sep & 5,000 & 44.3 & 44.3 & +1.87 & 1.89 & Claude, ChatGPT \\
10 & Verita & 19 Sep & -- & 41.8 & 45.5 & $-$1.90 & 1.50 & ChatGPT \\
11 & Gerp & 16 Sep & 2,400 & 40.0 & 44.0 & $-$2.13 & 2.41 & Claude, ChatGPT \\
12 & Palver$^{\dagger}$ & 3 Oct & 5,000 & 43.2 & 47.2 & $-$2.15 & 1.44 & Claude, ChatGPT \\
13 & Futura & 15 Sep & -- & 40.8 & 40.2 & +2.51 & 3.19 & ChatGPT \\
14 & Quaest$^{\dagger}$ & 3 Oct & 3,702 & 45.8 & 44.8 & +2.87 & 0.65 & Claude, ChatGPT \\
15 & PoderData & 23 Sep & 3,000 & 43.0 & 42.0 & +2.87 & 2.11 & Claude, ChatGPT \\
16 & Meio/Ideia & 28 Sep & 2,000 & 40.1 & 39.1 & +2.89 & 3.71 & Claude, ChatGPT \\
17 & PoderData$^{\dagger}$ & 2 Oct & 4,000 & 44.8 & 42.8 & +3.86 & 1.32 & Claude, ChatGPT \\
18 & Datatrends & 30 Sep & 2,000 & 44.6 & 42.4 & +4.04 & 1.56 & ChatGPT \\
19 & AtlasIntel & 22 Sep & 5,015 & 46.3 & 43.9 & +4.27 & 1.34 & Claude, ChatGPT, Gemini \\
20 & AtlasIntel$^{\dagger}$ & 2 Oct & 4,945 & 47.0 & 44.1 & +4.77 & 1.30 & Claude, ChatGPT \\
21 & Datafolha$^{\dagger}$ & 3 Oct & 4,006 & 45.5 & 42.4 & +4.90 & 1.32 & Claude, ChatGPT \\
22 & AtlasIntel & 28 Sep & 5,005 & 46.2 & 43.1 & +4.97 & 1.45 & Claude, ChatGPT \\
23 & Nexus/BTG & 20 Sep & 2,006 & 43.0 & 39.8 & +5.10 & 2.69 & Claude, ChatGPT, Gemini \\
24 & Vox & 28 Sep & 2,100 & 45.7 & 42.0 & +5.54 & 1.55 & Claude \\
25 & Real Time Big Data & 30 Sep & 2,000 & 45.7 & 41.5 & +6.13 & 1.58 & Claude, ChatGPT \\
25 & Real Time Big Data & 23 Sep & 2,000 & 43.6 & 39.4 & +6.13 & 2.65 & Claude, ChatGPT, Gemini \\
27 & Datafolha & 1 Oct & 2,506 & 45.4 & 41.1 & +6.19 & 1.70 & Claude, ChatGPT \\
28 & Datafolha & 23 Sep & 2,002 & 43.9 & 39.5 & +6.26 & 2.53 & Claude, ChatGPT, Gemini \\
29 & American Analytics & 20 Sep & 2,000 & 43.9 & 39.3 & +6.49 & 2.56 & Claude \\
29 & Indexa & 13 Sep & 2,000 & 43.9 & 39.3 & +6.49 & 2.56 & Claude \\
31 & Quaest & 20 Sep & 2,004 & 43.3 & 38.6 & +6.55 & 2.95 & Claude, ChatGPT, Gemini \\
32 & Nexus/BTG & 27 Sep & 2,000 & 44.2 & 38.9 & +7.13 & 2.58 & Claude, ChatGPT \\
33 & CNT/MDA$^{\dagger}$ & 2 Oct & 2,007 & 47.8 & 42.2 & +7.53 & 1.55 & Claude, ChatGPT \\
34 & Quaest & 27 Sep & 2,004 & 45.5 & 39.6 & +7.70 & 2.12 & Claude, ChatGPT \\
35 & Indexa & 29 Sep & 2,000 & 45.6 & 39.8 & +7.72 & 2.08 & Claude, ChatGPT \\
36 & Alfa Inteligencia & 23 Sep & 2,700 & 44.9 & 37.1 & +9.74 & 2.91 & Claude \\
37 & CNT/MDA & 13 Sep & 2,002 & 46.8 & 35.1 & +13.55 & 3.40 & Claude, ChatGPT \\
\bottomrule
\end{tabular}%
}
\end{table}

\section{Reference polls of the 2022 election used by B4}\label{app:b4}
\begin{table}[H]
\centering
\small
\caption{The four final polls of the 2022 election that enter B4, as tabulated in Claude's package (valid-vote percentages of Lula and Bolsonaro), their simple mean and the official 2022 first-round result. Field dates, registry numbers, scenarios and sources of the four polls were not verified here, and the transformation to valid votes is as tabulated; source-level verification is pending. B4 is an exploratory post-outcome specification (Section~\ref{sec:baselines}).}\label{tab:b4}
\vspace{3pt}
\begin{tabular}{L{6.2cm}rr}
\toprule
 & Lula (\%) & Bolsonaro (\%) \\
\midrule
Datafolha & 50.0 & 36.0 \\
Ipec & 51.0 & 37.0 \\
Quaest & 49.0 & 38.0 \\
AtlasIntel & 50.3 & 41.1 \\
\midrule
Simple mean of the four polls & 50.075 & 38.025 \\
Official result, 2022 first round & 48.43 & 43.20 \\
\midrule
Official minus mean (B4 shift) & $-$1.645 & +5.175 \\
\bottomrule
\end{tabular}
\end{table}

\section{Consistency checks of the market data packages}\label{app:ver}
\begin{table}[H]
\centering
\small
\caption{Checks applied to the two market data packages (prices at 05:00 UTC = 02:00 Brasília, and at 08:00 UTC = 05:00 Brasília). The checks test internal consistency; they cannot show that the transcription of the API responses is exact.}\label{tab:verif}
\vspace{3pt}
\begin{tabular}{L{4.8cm}L{9.8cm}}
\toprule
Check & Result \\
\midrule
File integrity & 342/342 and 255/255 files match the SHA-256 inventory of their package (02:00 and 05:00 packages) \\
Catalog of contracts & 245 contracts in both packages; labels, events, types, volumes and questions identical; the realized-outcome field is blank in the 05:00 package and 0 in the 02:00 package for 29 contracts collected by neither package \\
Resolution by a separate rule (all 245 catalog contracts) & collected set (135): 131 resolved and 4 election-winner contracts left unresolved, as in both packages, 0 disagreements; uncollected (110): 78 resolved and 32 election-winner contracts unresolved, 0 disagreements with the 02:00 package and 29 with the 05:00 package (the blank fields above) \\
Conflicting Kalshi candles inside a package & 0 and 0 (same market and end time, different values in two files) \\
Snapshots recomputed from the transcribed API records & 02:00 package: 899/899 priced contract-days of its 135 contracts (945 rows); 05:00 package: 1,176/1,176 priced contract-days of its 185 contracts (1,295 rows); reproduced to $10^{-6}$ \\
Polymarket, package against package & 1,620 of 1,620 matched price points identical (maximum difference 0.000) over the 90 collected Polymarket contracts; 12 later readings of 5 October have no counterpart \\
Kalshi, package against package & 950 of 951 overlapping hourly candles of the 45 collected Kalshi contracts identical in all fields; the other differs in one bid (0.14 against 0.15) and enters no snapshot \\
Timing: 05:00 against 02:00 Brasília & scoring set: 871 contract-days, median $|\Delta|$ 0.000, 90th percentile 0.013, maximum 0.097, 89\% at most one percentage point; collected set: 899 contract-days, 0.000, 0.013, 0.097, 89\% \\
Price mass of uncollected contracts (05:00 package) & Kalshi third place: 2.8--12.9\% of the summed prices of the event on each day; other place, margin and runoff-qualification events: at most 0.9\% \\
\bottomrule
\end{tabular}
\end{table}

\section{Daily probability that Flávio finishes first (two-candidate comparison)}\label{app:daily}
\begin{table}[H]
\centering
\footnotesize
\caption{Probability that Flávio finishes first in the two-candidate Lula/Flávio comparison, by day. Assistants at delivery (02:00--02:24 Brasília; Claude's round 3 at 07:44); markets: two-price index $q_F=p_F/(p_F+p_L)$ from observations targeted at 02:00. No ChatGPT probability for 28 September is available in the standardized files.}\label{tab:daily}
\vspace{3pt}
\begin{tabular}{lrrrrr}
\toprule
Date (2026) & ChatGPT & Claude & Gemini & Polymarket & Kalshi \\
\midrule
28 Sep & -- & 0.52 & 0.16 & 0.26 & 0.27 \\
29 Sep & 0.31 & 0.35 & 0.15 & 0.26 & 0.27 \\
30 Sep & 0.37 & 0.41 & 0.14 & 0.26 & 0.26 \\
1 Oct & 0.41 & 0.45 & 0.15 & 0.31 & 0.29 \\
2 Oct & 0.42 & 0.39 & 0.15 & 0.28 & 0.27 \\
3 Oct & 0.42 & 0.43 & 0.15 & 0.26 & 0.25 \\
4 Oct & 0.46 & 0.60 & 0.15 & 0.39 & 0.38 \\
\bottomrule
\end{tabular}
\end{table}

\section{Trading volume of the market contracts}\label{app:vol}
\begin{table}[H]
\centering
\footnotesize
\caption{Trading volume recorded in the catalog for the 135 contracts of the collected set, by event type; the four election-winner contracts enter no score. The capture time and accumulation period must be specified before these totals can be interpreted as pre-election trading activity. Polymarket volume is in US dollars and Kalshi volume in contracts, so the two columns of the two platforms are not comparable in size.}\label{tab:vol}
\vspace{3pt}
\begin{tabular}{llrrr}
\toprule
Platform & Event type & Contracts & Total volume & Median volume \\
\midrule
Polymarket & First-round winner & 12 & 1,697,465 & 9,409 \\
Polymarket & Second place & 6 & 6,150,089 & 1,010,263 \\
Polymarket & Third place & 6 & 1,758,931 & 205,567 \\
Polymarket & Fourth place & 12 & 7,036 & 246 \\
Polymarket & Margin of victory & 9 & 1,312,806 & 141,887 \\
Polymarket & Outright first-round win & 1 & 606,993 & 606,993 \\
Polymarket & Runoff qualification & 5 & 1,276,512 & 69,683 \\
Polymarket & Lula vote share & 11 & 85,348 & 4,812 \\
Polymarket & Flávio vote share & 11 & 285,545 & 11,318 \\
Polymarket & Cury vote share & 5 & 45,857 & 9,695 \\
Polymarket & Renan vote share & 5 & 217,277 & 14,375 \\
Polymarket & Turnout (percent bins) & 5 & 9,231 & 1,317 \\
Polymarket & Election winner & 2 & 34,597,804 & 17,298,902 \\
Kalshi & First-round winner & 6 & 1,259,635 & 4,244 \\
Kalshi & Second place & 6 & 196,262 & 5,404 \\
Kalshi & Third place & 6 & 153,638 & 20,313 \\
Kalshi & Margin of victory & 10 & 200,525 & 9,557 \\
Kalshi & Outright first-round win & 1 & 200,392 & 200,392 \\
Kalshi & Runoff qualification & 5 & 13,490 & 3,703 \\
Kalshi & Turnout (number of voters) & 9 & 9,886 & 400 \\
Kalshi & Election winner & 2 & 3,719,265 & 1,859,633 \\
\bottomrule
\end{tabular}
\end{table}

\section{Reproducibility}\label{app:repro}
The code and data are in the public repository \url{https://github.com/graphs4ai/brazil-2026-ai-election-forecasts}. Its folders mirror the project layout that the scripts expect:
\begin{itemize}
\item \nolinkurl{chatgpt/}, \nolinkurl{claude/} and \nolinkurl{gemini/}: the assistants' packages as delivered, without their written reports. Each has a \texttt{previs\~ao/} folder with the four standardized files (\texttt{previsoes\_*.csv}, \texttt{probabilidades\_*.csv}, \texttt{pesquisas\_*.csv} and \texttt{premissas\_*.csv}) and the assistant's own code and data, and an \texttt{an\'alise/} folder with the assistant's own metrics, which are compared with, not used as inputs to, the recomputation. Claude's register of the time is \texttt{claude/\allowbreak previs\~ao/\allowbreak dados/\allowbreak historico\_estimativas.csv}.
\item \texttt{mercados/\allowbreak mercados-new/} and \texttt{mercados/\allowbreak mercados-old/}: the market packages read at 02:00 and 05:00 Brasília, with the transcribed API records and their inventories in \nolinkurl{brutos/}.
\item \nolinkurl{artigo_arxiv/codigo/}: analysis scripts 01--08.
\item \nolinkurl{artigo_arxiv/dados/}: the derived tables written by these scripts, with the consistency checks of the market packages in \nolinkurl{market_verification/}. The folder also holds three kinds of files that no script writes: the console output of scripts 05 and 07 (\nolinkurl{market_verification/console_output.txt} and \nolinkurl{compare_console.txt}), a summary of the market checks (\nolinkurl{market_verification/verification_report.md}) and the log of the failed direct API collection attempt (\nolinkurl{mercados_brutos_api/}; Section~\ref{sec:data-markets}).
\item \nolinkurl{artigo_arxiv/coleta/}: the market-data collector, which was not used for the results.
\end{itemize}
The \nolinkurl{README.md} at the root gives the execution instructions, and \nolinkurl{requirements.txt} lists the Python packages (numpy, pandas and matplotlib).

From the repository root, the scripts run in this order: 01 (unify the assistants' files, recompute metrics), 01b (field-by-field comparison of Claude's standardized files with its register), 02 (harmonize polls, provenance audit), 03 (poll baselines), 04 (error decomposition, revisions, combinations), 04b (accuracy of the individual polls and the selected-and-weighted reconstruction), 03b (availability sensitivity of the poll baseline; it reads the poll release dates written by 04b), 05 (consistency checks of the market packages), 06 (market layer), 07 (comparison), 07b (date-window, truncation and observation-age sensitivities) and 08 (figures; each claim in a figure title is asserted against the data). On a fresh clone in which \nolinkurl{artigo_arxiv/dados/} was emptied of everything the scripts write, this sequence reproduced every derived table byte for byte (Python 3.12, numpy 2.2, pandas 2.2 and matplotlib 3.10). The only random draws, those of the poll bootstrap (script 03), use the fixed seed 20261004. Script 08 writes the figures, in PDF and PNG, to \nolinkurl{artigo_arxiv/figuras/}, which is not tracked: Figures 1--5 are \nolinkurl{fig2_final_round}, \nolinkurl{fig1_headline}, \nolinkurl{fig3_error_tracking}, \nolinkurl{fig5_final_polls} and \nolinkurl{fig4_markets}, respectively.

Two further scripts are not in the repository: 09, which writes this manuscript (every number in the text and tables is written by the script) and copies the figures to \nolinkurl{figures/figure1_final_round.pdf}, \nolinkurl{figures/figure2_probabilities.pdf}, \nolinkurl{figures/figure3_error_tracking.pdf}, \nolinkurl{figures/figure4_eve_polls.pdf} and \nolinkurl{figures/figure5_markets.pdf}, the names used in the manuscript source; and 10, which re-computes the numbers and table cells from the input files (811 checks pass; they are computational cross-checks against the same inputs, not an external validation of those inputs).

\end{document}